\documentclass[twocolumn,twocolappendix]{aastex7}
\usepackage{placeins}           
\usepackage{url}
\usepackage{amsmath}
\usepackage{xspace}
\usepackage{lipsum}
\usepackage{array}

\let\oldAA\AA
\renewcommand{\AA}{{\text{\normalfont\oldAA}}}

\usepackage{xcolor}
\usepackage{booktabs}

\newcommand{\lya}{Ly$\alpha$}
\newcommand{\ha}{H$\alpha$}
\newcommand{\hg}{H$\gamma$}
\newcommand{\hb}{H$\beta$}
\newcommand{\oiii}{[\ion{O}{3}]}
\newcommand{\oii}{[\ion{O}{2}]}
\newcommand{\heii}{\ion{He}{2}}

\newcommand{\civ}{\ion{C}{4}}
\newcommand{\nv}{\ion{N}{5}}
\newcommand{\niv}{\ion{N}{4}]}
\newcommand{\niii}{\ion{N}{3}]}
\newcommand{\ciii}{\ion{C}{3}]}
\newcommand{\uvoiii}{\ion{O}{3}]}
\newcommand{\feii}{\ion{Fe}{2}}

\shorttitle{}
\shortauthors{}
\graphicspath{{./}{figures/}}

\begin{document}

\title{
DIVER: Nitrogen Enrichment and High-density Ionized Gas across Galaxies, AGNs and LRDs
}

\author[0009-0003-4133-0292]{Sijia Cai}
\affiliation{Department of Astronomy, Tsinghua University, Beijing 100084, China}
\email{caisj23@mails.tsinghua.edu.cn}

\author[0000-0001-8467-6478]{Zheng Cai}
\affiliation{Department of Astronomy, Tsinghua University, Beijing 100084, China}
\email{zcai@tsinghua.edu.cn}

\author[0000-0001-6052-4234]{Xiaojing Lin}
\affiliation{Department of Astronomy, Tsinghua University, Beijing 100084, China}
\affiliation{Department of Astronomy, School of Science, Westlake University, Hangzhou 310030, Zhejiang Province, People’s Republic of China}
\email{xiaojinglin.astro@gmail.com}

\author[0000-0003-3307-7525]{Yongda Zhu}
\affiliation{Steward Observatory, University of Arizona, 933 North Cherry Avenue, Tucson, AZ 85721, USA}
\email{yongdaz@arizona.edu}

\author[0000-0002-4622-6617]{Fengwu Sun}
\affiliation{Department of Astronomy, School of Science, Westlake University, Hangzhou 310030, Zhejiang Province, People’s Republic of China}
\email{sunfengwu@westlake.edu.cn}

\author[0000-0003-1344-9475]{Eiichi Egami}
\affiliation{Steward Observatory, University of Arizona, 933 North Cherry Avenue, Tucson, AZ 85721, USA}
\email{egami@arizona.edu}

\author[0000-0003-3310-0131]{Xiaohui Fan}
\affiliation{Steward Observatory, University of Arizona, 933 North Cherry Avenue, Tucson, AZ 85721, USA}
\email{xfan@arizona.edu}

\author[0000-0002-1620-0897]{Fuyan Bian}
\affiliation{European Southern Observatory, Alonso de Córdova 3107, Casilla 19001, Vitacura, Santiago 19, Chile}
\affiliation{Chinese Academy of Sciences South America Center for Astronomy, National Astronomical Observatories, CAS, Beijing 100101, People’s Republic of China}
\email{fuyan.bian@eso.org}

\author[0000-0002-8651-9879]{Andrew J.\ Bunker}
\affiliation{Department of Physics, University of Oxford, Denys Wilkinson Building, Keble Road, Oxford OX13RH, U.K.}
\email{andy.bunker@physics.ox.ac.uk}

\author[0000-0003-4565-8239]{Kevin Hainline}
\affiliation{Steward Observatory, University of Arizona, 933 North Cherry Avenue, Tucson, AZ 85721, USA}
\email{kevinhainline@arizona.edu}

\author[0000-0002-2634-9169]{Ryota Ikeda}
\affiliation{Leiden Observatory, Leiden University, P.O. Box 9513, 2300 RA Leiden, The Netherlands}
\email{ryota195ikeda@gmail.com}

\author[0000-0001-6251-649X]{Mingyu Li}
\affiliation{Department of Astronomy, Tsinghua University, Beijing 100084, China}
\email{lmy22@mails.tsinghua.edu.cn}

\author[0000-0002-6221-1829]{Jianwei Lyu}
\affiliation{School of Astronomy and Space Science, Nanjing University, Nanjing 210093, People’s Republic of China}
\affiliation{Key Laboratory of Modern Astronomy and Astrophysics, Nanjing University, Ministry of Education, Nanjing 210093, People’s Republic of China}
\email{jianwei@nju.edu.cn}

\author[0000-0002-4985-3819]{Roberto Maiolino}
\affiliation{Kavli Institute for Cosmology, University of Cambridge, Madingley Road, Cambridge, CB3 0HA, UK}
\affiliation{Cavendish Laboratory - Astrophysics Group, University of Cambridge, 19 JJ Thomson Avenue, Cambridge, CB3 0HE, UK}
\affiliation{Department of Physics and Astronomy, University College London, Gower Street, London WC1E 6BT, UK}
\email{rm665@cam.ac.uk}

\author[0000-0003-2965-5070]{Kimihiko Nakajima}
\affiliation{Institute of Liberal Arts and Science, Kanazawa University, Kakuma-machi, Kanazawa, Ishikawa, 920-1192, Japan}
\email{knakajima@staff.kanazawa-u.ac.jp}

\author[0000-0002-4271-0364]{Brant Robertson}
\affiliation{Department of Astronomy \& Astrophysics, University of California Santa Cruz, 1156 High St, Santa Cruz, CA 95064}
\affiliation{Institute of Astronomy, University of Cambridge, Madingley Road, Cambridge CB3 0HA, UK}
\email{brant@ucsc.edu}

\author[orcid=0009-0002-8312-1002]{Xiaohan Wang}
\affiliation{Department of Astronomy, School of Science, Westlake University, Hangzhou 310030, Zhejiang Province, People’s Republic of China}
\affiliation{Institute of Natural Sciences, Westlake Institute for Advanced Study, Hangzhou, Zhejiang 310024, People’s Republic of China}
\email{wangxiaohan27@westlake.edu.cn}

\author[0000-0003-0111-8249]{Yunjing Wu}
\affiliation{Kavli Institute for the Physics and Mathematics of the Universe (WPI), The University of Tokyo Institutes for Advanced Study, The University of Tokyo, Kashiwa, Chiba 277-8583, Japan}
\affiliation{Center for Data-Driven Discovery, Kavli IPMU (WPI), UTIAS, The University of Tokyo, Kashiwa, Chiba 277-8583, Japan}
\email{yunjing.wu@ipmu.jp}

\author[0000-0002-1574-2045]{Junyu Zhang}
\affiliation{Steward Observatory, University of Arizona, 933 North Cherry Avenue, Tucson, AZ 85721, USA}
\email{junyuzhang@arizona.edu}

\correspondingauthor{\href{mailto:zcai@tsinghua.edu.cn}{Zheng Cai}}


\begin{abstract}

JWST has uncovered a growing population of high-redshift galaxies with unusually strong rest-frame ultraviolet (UV) nitrogen emission, whose origin remains uncertain.
We present five nitrogen-emitters (N-emitters) at $5<z<9$ uniformly selected from DIVER, a deep JWST/NIRSpec rest-frame UV spectroscopic survey, using 20.6 hours per mask of G140M/F070LP observations.
The sample comprises two star-forming galaxies, two broad-line active galactic nuclei (AGNs), and a Little Red Dot.
Spanning $-20.6\lesssim M_{1500}\lesssim-19.3$, our sample extends detailed UV-line studies to fainter systems.
Their N/O ratios lie 0.7--1.5 dex above those of local metal-poor \ion{H}{2} regions at comparable O/H, while four of them also show elevated N/C without enhanced C/O, consistent with CNO-processed enrichment.
Four sources have $\log(n_{\rm e}/{\rm cm^{-3}})=4.9$--5.6, 
and UV diagnostics indicate hard ionizing radiation fields associated with AGN activity or star formation.
The two star-forming galaxies have $\log(M_\star/M_\odot)\sim8$ and 
recent starbursts with $\mathrm{SFR}_{10\,\mathrm{Myr}}/\mathrm{SFR}_{100\,\mathrm{Myr}}\simeq7$--10,
with one reaching a stellar-mass surface density of $\sim10^{2.5}~M_\odot~{\rm pc^{-2}}$.
The N-emitter incidence tentatively increases with redshift and is higher among broad-\ha\ AGNs than star-forming galaxies, although limited by small-number statistics.
Although the specific stellar polluters remain uncertain, our results favor massive-star enrichment in dense ionized gas environments, with AGN activity potentially linked through shared nuclear conditions and enhanced nitrogen-line visibility.

\end{abstract}



\section{Introduction} \label{sec:intro}

The elemental abundance patterns of galaxies encode the nucleosynthetic channels and enrichment timescales that govern their formation and evolution \citep{Nomoto2013ARA&A..51..457N,Maiolino2019A&ARv..27....3M}. 
Nitrogen is produced through CNO-cycle hydrogen burning, using either carbon and oxygen synthesized within the same star (primary nitrogen) or those inherited at birth (secondary nitrogen).
Whereas oxygen is released predominantly by short-lived massive stars, nitrogen receives both a prompt contribution from massive stars and a delayed contribution from intermediate-mass asymptotic giant branch (AGB) stars, which return processed material through stellar winds \citep{Vincenzo2016MNRAS.458.3466V}. 
The interplay between primary production, metallicity-dependent secondary production, and delayed release helps explain the low-metallicity N/O plateau and the rise toward higher O/H observed in local star-forming galaxies \citep{Pilyugin2012MNRAS.424.2316P}. 
Substantially elevated N/O at low O/H therefore departs from this familiar abundance sequence, providing a sensitive probe of stellar yields, enrichment timescales, and the effects of gas flows.

JWST/NIRSpec observations of early galaxies at $z\gtrsim10$ \citep[e.g., GN-z11, GHZ2, and MoM-z14;][]{Bunker2023A&A...677A..88B,Cameron2023MNRAS.523.3516C,Castellano2024ApJ...972..143C,Zavala2025NatAs...9..155Z,Naidu2026OJAp....956033N} have revealed evidence for substantial nitrogen enhancement within the first few hundred million years of cosmic history, bringing the origin of nitrogen-rich gas in young, metal-poor galaxies into sharp focus.
These systems are commonly referred to as nitrogen-emitters (N-emitters) or nitrogen-enhanced galaxies.
At $z=10.603$, GN-z11 exhibits strong \niv\,$\lambda1486$ and \niii\,$\lambda1750$ emission, implying unusually super-solar N/O at sub-solar O/H \citep{Bunker2023A&A...677A..88B,Cameron2023MNRAS.523.3516C}.
The extremely high gas densities (\(\sim10^{10}~\mathrm{cm^{-3}}\)), typical of AGN broad-line regions, together with other spectroscopic signatures, have been interpreted as evidence for a possible active galactic nucleus \citep[AGN;][]{Maiolino2024Natur.627...59M,Koller2026arXiv261210943K}, 
while the association of dense gas with strong nitrogen emission has been linked to intense, clustered star formation \citep{Senchyna2024ApJ...966...92S,AlvarezMarquez2025A&A...695A.250A,Koller2026arXiv261210943K}.
Proposed enrichment channels include very massive stars (VMSs) and supermassive stars (SMSs) in proto-globular-cluster (proto-GC) environments \citep{Vink2023A&A...679L...9V,Charbonnel2023A&A...673L...7C,Chen2026arXiv260812699C}.
At $z=12.34$, the nitrogen-rich abundance pattern and high stellar surface density of GHZ2 have similarly motivated a connection to proto-GC formation \citep{Castellano2024ApJ...972..143C,Zavala2025NatAs...9..155Z}.
Its UV and optical diagnostics permit both stellar and AGN ionization \citep{Calabro2024ApJ...975..245C}, although the photoionization analysis of \citet{Zhu2026ApJ...998....5Z} favors an AGN contribution.
Nitrogen emission and a high inferred N/C ratio in MoM-z14 at $z=14.44$, only $\sim280$ Myr after the Big Bang, have also motivated comparisons with GC abundance patterns and a possible role for SMS enrichment \citep{Naidu2026OJAp....956033N}.
Compact structures and young stellar populations recur among N-emitters \citep{Harikane2024ApJ...960...56H,Schaerer2024A&A...687L..11S,Navarro-Carrera2025ApJ...993..194N,Curti2025A&A...697A..89C}, but neither their enrichment sources nor their ionizing engines are settled.

Explaining nitrogen enhancement requires identifying both the stars that produce nitrogen and the processes that release and retain their ejecta in the emitting gas.
Young massive stars provide a prompt channel, with rotational mixing enhancing primary nitrogen production in Population~\textsc{iii} and extremely metal-poor stars \citep{Nandal2024A&A...688A.142N}, and mass loss or binary stripping exposing processed layers that can be expelled through nitrogen-rich winds \citep{Berg2026ApJ..1003..112B}.
Observational support comes from broadened \heii\ emission and the blue bump feature associated with WN-type Wolf-Rayet stars \citep{Berg2026ApJ..1003..112B}, and from strong P-Cygni profiles and broad \heii\ emission reproduced by populations containing VMSs \citep{MarquesChaves2026A&A...711L...3M,Yang2026arXiv260818212Y,Torralba2026arXiv261029887T}.
Such wind enrichment may produce a short-lived nitrogen-rich phase, consistent with the preferential detection of \niv\ at extreme \oiii+\hb\ equivalent widths \citep{Topping2025ApJ...980..225T}.
Another proposed prompt channel invokes winds from SMSs formed through runaway collisions in proto-GCs \citep{MarquesChaves2024A&A...681A..30M}.
Similarities between N-emitter and globular-cluster-star abundance patterns support the broader proto-GC connection \citep{Isobe2023ApJ...959..100I,Ji2026MNRAS.545f2110J}, while models mixing SMS ejecta with ambient gas can reproduce observed CNO ratios \citep{Ebihara2026A&A...710A.239E}.
A delayed alternative involves hot-bottom burning in massive AGB stars from an earlier stellar generation and retention of their nitrogen-rich winds within a massive star cluster \citep{Karakas2014PASA...31...30K,DAntona2023A&A...680L..19D}.
Cosmological zoom-in simulations have revealed a similar scenario, whereby nitrogen enrichment is associated with AGB winds in clustered star formation after the first supernova-driven winds have expelled the initially oxygen-enriched gas \citep{McClymont2026MNRAS.548ag016M}.
Preferential loss of oxygen-rich supernova ejecta can further increase the N/O of the remaining gas \citep{Stiavelli2025ApJ...981..136S,Rizzuti2025A&A...697A..96R}.
Broad Balmer emission \citep{Larson2023ApJ...953L..29L,Ubler2023A&A...677A.145U} and associated X-ray emission \citep{Napolitano2025ApJ...989...75N} also provide evidence for accreting black holes in some N-emitter hosts.
Nitrogen enhancement in stacked JWST broad-line AGN spectra has motivated a scenario linking dense nuclear star formation, retention of nitrogen-rich gas, and black hole seed formation \citep{Isobe2025MNRAS.541L..71I}.
How much the observed association with AGNs reflects their ionizing radiation, environments favorable to nitrogen enrichment and retention, or both remains uncertain.

Distinguishing these scenarios requires joint constraints on the stellar populations and the nitrogen-emitting gas.
Nebular line diagnostics reveal high gas densities \citep{Topping2024MNRAS.529.3301T,Helton2026arXiv260938080H,Koller2026arXiv261210943K}, UV--optical abundance differences indicate chemical stratification \citep{Ji2024MNRAS.535..881J,Cataldi2026A&A...709A.199C,Cameron2026MNRAS.552g1575C}, and nebular spectra can admit competing stellar and AGN interpretations \citep{Tacchella2025MNRAS.540..851T}.
Deep rest-UV grating spectroscopy can address these uncertainties by separating broad and narrow components, resolving density-sensitive doublets, and measuring nitrogen alongside carbon, oxygen, and helium lines.
The fraction of sources with detectable nitrogen emission provides complementary constraints on how this phenomenon varies with redshift and host population.
Archival studies have enlarged nitrogen-enhanced samples and reported increasing fractions toward higher redshift \citep{Morel2026A&A...710A.321M,Rusakov2026arXiv260618334R}, but their interpretation remains sensitive to target selection and line detectability, with current UV selections favoring strongly enriched gas \citep{Zhu2025ApJ...994L..29Z}.
Combining deep spectroscopy with a uniformly observed parent sample and explicit nitrogen-line sensitivity criteria is therefore essential for connecting physical diagnostics with the incidence of detectable nitrogen emission.

In this work, we present five N-emitters at $5<z<9$ identified in DIVER (Deep Insights into UV Spectroscopy at the Epoch of Reionization), the deep JWST/NIRSpec medium-resolution rest-frame UV spectroscopic survey of reionization-era galaxies \citep{Lin2025jwst.prop.8018L}. 
Our sample comprises two star-forming galaxies, two broad-line AGNs (BLAGNs) without typical little red dot (LRD) characteristics, and one LRD.
Section~\ref{sec:obs} describes the data and sample selection;
Section~\ref{sec:results} presents the nebular and host properties and N-emitter incidence;
Section~\ref{sec:discussion} discusses the origin of the nitrogen-rich gas and its possible connections to proto-GC formation and AGN activity;
and Section~\ref{sec:conclusion} summarizes our conclusions.
Throughout this work we adopt a flat $\Lambda$CDM cosmology consistent with \citet{Planck2020A&A...641A...6P}, with $H_0 = 67.7~\mathrm{km\,s^{-1}\,Mpc^{-1}}$, $\Omega_{\rm m}=0.31$, and $\Omega_\Lambda=0.69$. 
We adopt the solar abundance scale of \citet{Asplund2021A&A...653A.141A}, with $Z_\odot=0.0139$, $12+\log(\mathrm{O/H})_\odot=8.69$, $\log(\mathrm{N/O})_\odot=-0.86$, and $\log(\mathrm{C/O})_\odot=-0.23$.
Unless otherwise stated, we report median values with uncertainties spanning the 16th--84th percentiles.

\section{Observations and Sample Construction} \label{sec:obs}

The N-emitters reported in this work are identified from the deep, medium-resolution spectra obtained by DIVER \citep[JWST GO-8018; PI: X. Lin;][]{Lin2025jwst.prop.8018L}.
DIVER is a Cycle 4 JWST/NIRSpec multi-object spectroscopic program designed to construct a deep rest-frame UV spectroscopic census of high-redshift galaxies in GOODS-N. 
The completed observations yield 260 G140M/F070LP spectra, predominantly for sources at $3\lesssim z\lesssim10$, with 20.6 hr of on-source integration per mask, and 1011 PRISM/CLEAR spectra with 2.3 hr per mask.
The DIVER grating observations target galaxies with redshifts measured from grism spectroscopy or reported in the literature, allowing spectral overlap in the mask design.
We use the NIRCam imaging and photometric catalogs from the JADES DR5 \citep{Johnson2026arXiv260115954J,Robertson2026arXiv260115956R,Eisenstein2026ApJS..283....6E}. To determine systemic redshifts and characterize the physical properties of our sources, we further combine the DIVER data with available NIRSpec spectra from JADES DR4 \citep{Curtis-Lake2026MNRAS.549ag836C,Scholtz2026MNRAS.549ag939S}, EMERALD \citep[JWST GO-7935; PI: F. Sun;][]{Sun2025jwst.prop.7935S} and NIRCam wide-field slitless spectroscopy (WFSS) from the F444W FRESCO \citep{Oesch2023MNRAS.525.2864O,Meyer2024MNRAS.535.1067M,Covelo-Paz2025A&A...694A.178C} and the F356W CONGRESS \citep[F. Sun et al. in prep; ][]{Lin2026ApJ...997..207L}.

\subsection{NIRSpec Data Reduction}

We reduce the DIVER data (including G140M/F070LP and PRISM/CLEAR) with the SMILES NIRSpec workflow \citep{Zhu2026ApJ...997..301Z}, adapted to the present observing setup \citep{Zhu2026arXiv260819311Z}. 
The raw exposures are processed with the JWST pipeline v1.20.2 \citep{Bushouse2025zndo..17515973B} and CRDS context \texttt{jwst\_1464.pmap}. 
Detector-level processing includes customized cosmic-ray and snowball rejections, followed by $1/f$-noise removal before \texttt{calwebb\_spec2}. For G140M/F070LP, we extend the wavelength solution to $\simeq 3~\mu\mathrm{m}$ following \citet{Scholtz2026MNRAS.549ag939S}. 
For the analysis presented in this work, we use the spectra produced with the standard three-nod background subtraction.
The final spectra are coadded and extracted with \texttt{calwebb\_spec3} using a three-pixel-wide box aperture.
We apply the same reduction pipeline to DIVER PRISM/CLEAR and 
EMERALD G395M/F290LP observations mentioned below.

\begin{figure*}[!t]
\centering
\includegraphics[width=0.85\textwidth]{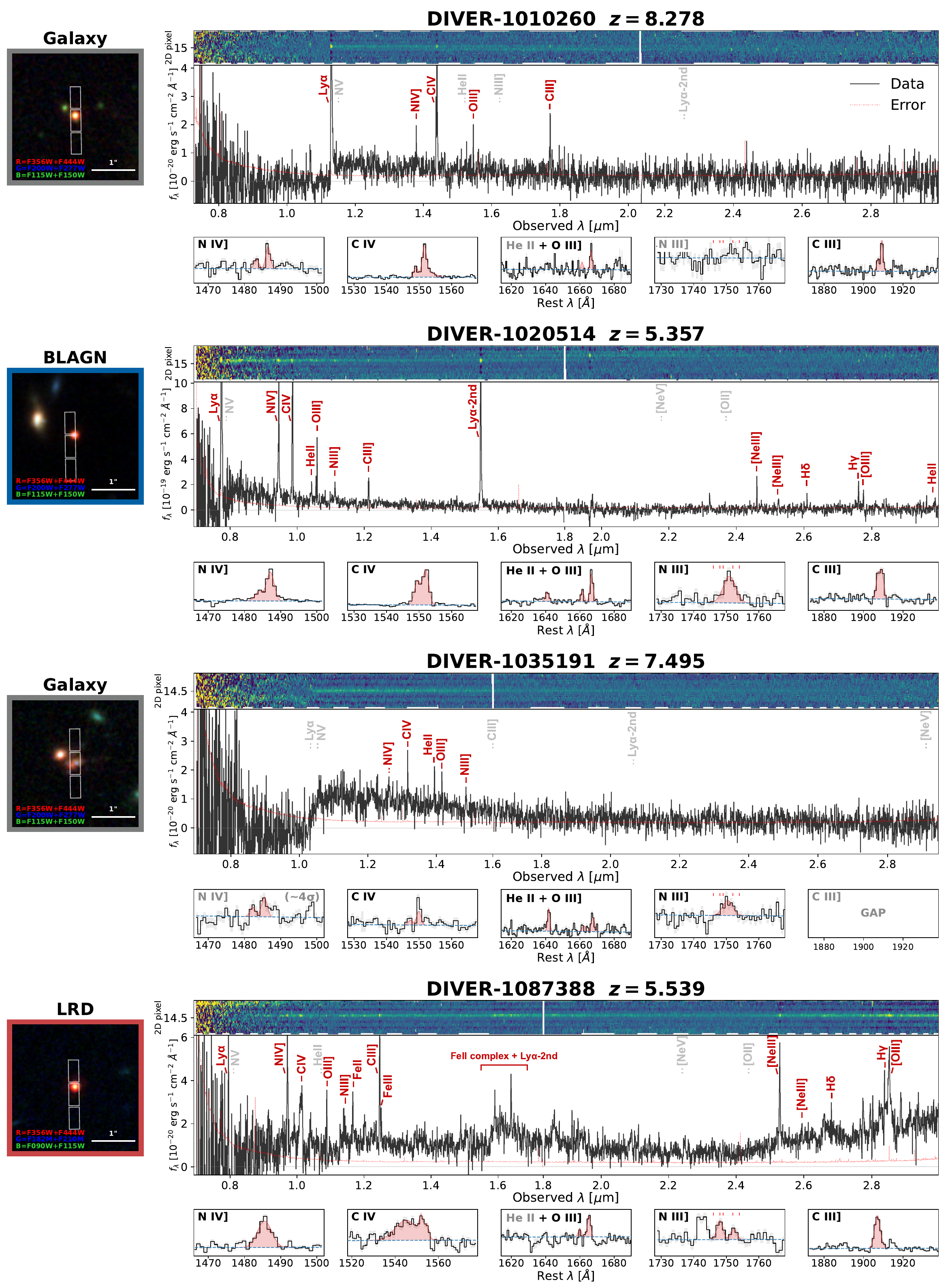}
\caption{JWST/NIRSpec observations of the five DIVER N-emitters. The left panels show the JWST/NIRCam RGB image from JADES DR5, with the white rectangles indicating the DIVER NIRSpec/MSA shutter positions. The source classifications are indicated above the images. The right panels show the DIVER G140M/F070LP 2D spectra together with the extracted 1D spectra. The lower panels show zoomed-in views of the key UV lines and their continuum (blue dashed line) and Gaussian (red solid line) fits. ``Ly$\alpha$-2nd'' denotes second-order contamination from the source's Ly$\alpha$ emission.}
\label{fig:spec}
\end{figure*}

\begin{figure*}[!t]
\centering
\figurenum{1}
\renewcommand{\theHfigure}{1continued}
\includegraphics[width=0.85\textwidth]{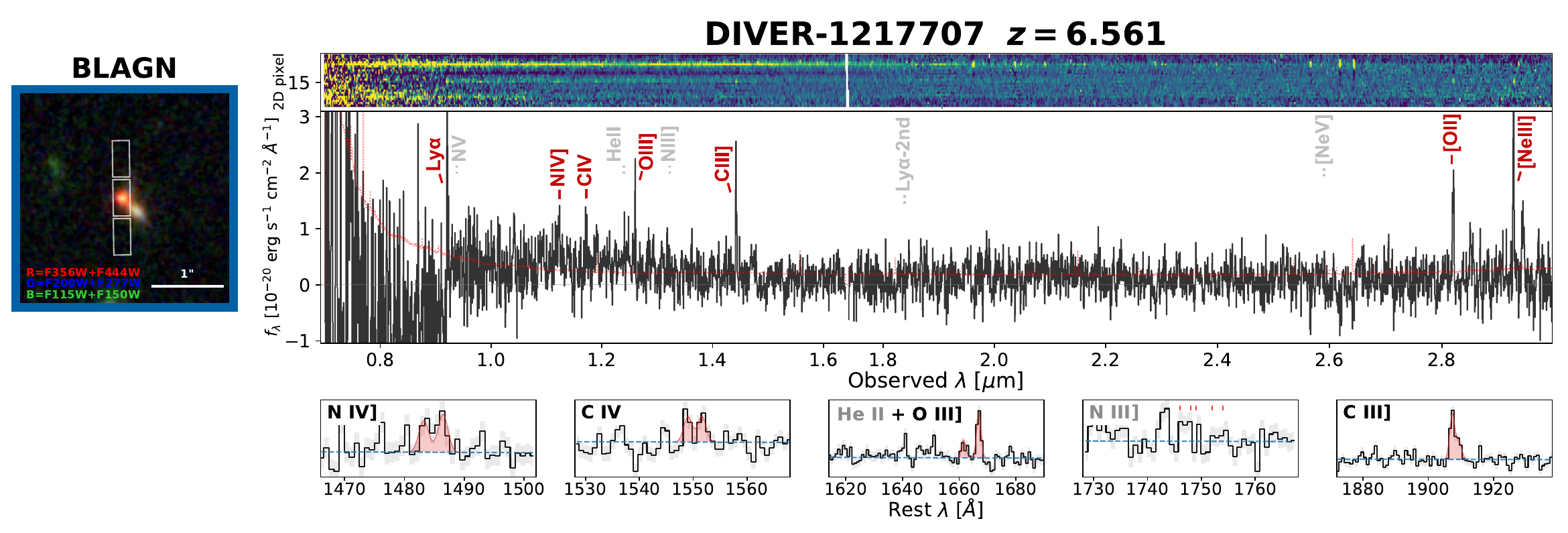}
\caption{\textit{Continued.}}
\label{fig:spec-continued}
\setcounter{figure}{1}
\end{figure*}

\subsection{DIVER UV-line Sample}

To construct the DIVER UV-line sample, we first measure rest-frame UV metal emission lines across the 260 DIVER G140M/F070LP spectra. 
To constrain the expected UV-line positions, particularly in G140M spectra with few detectable features, we adopt systemic redshifts from the available grating, grism, and PRISM spectra in order of decreasing spectral resolution.
First, we adopt JADES DR4 redshifts with \texttt{z\_spec\_flag=A}, representing robust solutions supported by emission lines detected at $\text{S/N} > 5$ in $R\sim1000$ spectra. 
For sources without high-quality grating spectroscopic redshifts, we adopt $z_{\rm xcf}$ derived jointly from FRESCO/F444W and CONGRESS/F356W slitless spectra via emission-line template cross-correlation \citep{Lin2026ApJ...997..207L}, requiring at least one grism line detection at $\text{S/N} > 3$ and $|z_{\rm phot}-z_{\rm xcf}| < 1$. 
Finally, for any remaining sources, redshifts are adopted from JADES or DIVER PRISM spectroscopy.

Line fluxes are measured from 1D NIRSpec grating spectra extracted using a three-pixel  ($0.3''$) spatial aperture. 
Fixing the systemic redshift to the predetermined value, we model the local continuum as a power law using line-free spectral windows. 
We then fit the rest-UV features, including \niv$\,\lambda\lambda1483,1486$, \civ$\,\lambda\lambda1548,1551$, \heii$\, \lambda1640$, \uvoiii$\,\lambda\lambda1661,1666$, \niii$\,\lambda1750$, and \ciii$\,\lambda\lambda1907,1909$, with Gaussian profiles convolved with a Gaussian approximation to the wavelength-dependent NIRSpec line-spread function.
Line centroids are allowed to shift by up to two pixels ($\approx13~\AA$ in the observed frame) from predicted systemic positions, while narrow-component intrinsic velocity dispersions are constrained to $0\text{--}350\,\text{km\,s}^{-1}$. Sources that require an additional broad component are evaluated separately in Section \ref{sec:n-emitter-sample}.
For spectrally resolved members of the \niv, \civ, and \ciii\ doublets, as well as the \niii\ multiplet, we fit individual components with separate Gaussians; otherwise, a single Gaussian profile is employed for the blended feature. 
The \uvoiii\ doublet flux ratio is fixed to $f_{\lambda1666}/f_{\lambda1661} = 2.49$. 
Integrated line fluxes and formal uncertainties are derived directly from the fit covariance matrix.

For the nitrogen lines central to this work, we also examine the coadded 2D spectra.
We fit the local continuum and emission lines in the 2D spectra, accounting for the spatial profile and instrumental spectral resolution. 
We calibrate the noise using nearby line-free regions and visually check that the emission is associated with the target trace, rather than bad pixels, artifacts, or contamination from other sources.

A line is classified as detected when its integrated flux satisfies $\text{S/N} \ge 5$, with $5\sigma$ upper limits reported otherwise. 
We consider a nitrogen feature robustly detected when it reaches $\mathrm{S/N}\geq5$ in both the 1D and 2D spectra.
We define the DIVER UV-line sample by requiring at least one rest-frame UV metal line detected at $\text{S/N} \ge 5$. 
This selection yields a final sample of 92 sources, including 82 \ciii, 24 \uvoiii, 22 \civ, 7 \heii, 4 \niv, and 3 \niii\ detections. 
Notably, \nv$\,\lambda1240$ emission is not robustly detected in any source in our sample.
Ly$\alpha$ emission is also detected in the DIVER spectra; a systematic analysis of its detection statistics and visibility is presented by \citet{Zhu2026arXiv260819311Z}.
We measure the luminosities and sizes of the sample, as detailed in Appendix~\ref{app:M1500+re}.
We identify broad-H$\alpha$ sources using the available NIRSpec/grating, NIRCam/WFSS and NIRSpec/PRISM spectra.
Among these, sources exhibiting a V-shaped UV-to-optical continuum in NIRSpec/PRISM spectra are classified as LRDs, and the others as BLAGNs.
The remaining sources are classified as galaxies, yielding 83 galaxies, 4 BLAGNs, and 5 LRDs.

\begin{table*}[t]
\centering
\begin{minipage}{0.85\textwidth}
\setlength{\tabcolsep}{4pt}
\renewcommand{\arraystretch}{1.05}
\caption{\centering Rest-UV line measurements and available spectroscopy of the DIVER N-emitter sample\protect\textsuperscript{\normalfont a}}
\label{tab:n-emitter-sample}
\fontsize{8}{9.6}\selectfont
\begin{tabular*}{\linewidth}{@{\extracolsep{\fill}}lccccc@{}}
\hline
\hline
DIVER ID\protect\textsuperscript{\normalfont b} & 1010260 & 1020514 & 1035191 & 1087388 & 1217707 \\
\hline
$z$ & 8.278 & 5.357 & 7.495 & 5.539 & 6.561 \\
\hline
$f(\text{\niv})$ & $2.9\pm0.5$ & $245.2\pm6.3$ & $2.1\pm0.5$ & $17.7\pm1.5$ & $2.8\pm0.5$ \\
$\mathrm{EW}_0(\text{\niv})$ & $6.9\pm1.2$ & $31.1\pm1.2$ & $2.5\pm0.6$ & $31.5\pm3.0$ & $9.9\pm2.1$ \\
$f(\text{\civ}_{\mathrm{narrow}})$ & $13.2\pm0.6$ & $288.1\pm7.2$ & $2.8\pm0.3$ & $5.5\pm0.9$ & $2.4\pm0.5$ \\
$\mathrm{EW}_0(\text{\civ}_{\mathrm{narrow}})$ & $38.4\pm5.0$ & $43.1\pm1.7$ & $3.8\pm0.5$ & $10.3\pm2.4$ & $9.5\pm2.0$ \\
$f(\text{\civ}_{\mathrm{broad}})$ & $5.1\pm0.9$ & \nodata & \nodata & $19.4\pm1.9$ & \nodata \\
$\mathrm{EW}_0(\text{\civ}_{\mathrm{broad}})$ & $14.8\pm3.5$ & \nodata & \nodata & $35.9\pm7.7$ & \nodata \\
$f(\text{\heii})$ & $<1.1$ & $24.5\pm4.1$ & $2.2\pm0.3$ & $<1.3$ & $<1.1$ \\
$\mathrm{EW}_0(\text{\heii})$ & $<3.0$ & $4.6\pm0.8$ & $3.6\pm0.5$ & $<1.9$ & $<4.8$ \\
$f(\text{\uvoiii})$ & $2.5\pm0.4$ & $89.7\pm5.3$ & $3.0\pm0.5$ & $5.3\pm0.9$ & $3.9\pm0.4$ \\
$\mathrm{EW}_0(\text{\uvoiii})$ & $7.3\pm1.4$ & $17.6\pm1.2$ & $5.0\pm0.9$ & $8.0\pm1.4$ & $18.5\pm2.3$ \\
$f(\text{\niii})$ & $<0.9$ & $40.4\pm4.4$ & $2.1\pm0.4$ & $3.3\pm0.5$ & $<1.1$ \\
$\mathrm{EW}_0(\text{\niii})$ & $<2.8$ & $9.7\pm1.1$ & $4.1\pm0.9$ & $4.6\pm0.8$ & $<5.9$ \\
$f(\text{\ciii})$ & $4.8\pm0.5$ & $53.0\pm3.7$ & \nodata & $12.9\pm0.8$ & $4.6\pm0.4$ \\
$\mathrm{EW}_0(\text{\ciii})$ & $18.1\pm2.2$ & $17.7\pm1.4$ & \nodata & $16.3\pm1.3$ & $29.8\pm3.3$ \\
\hline
JADES DR4 & Y & N & N & N & N \\
WFSS & Y & Y & Y & Y & Y \\
DIVER PRISM & N & Y & Y & N & Y \\
EMERALD G395M & Y & Y & N & N & N \\
\hline
Class & Galaxy & BLAGN & Galaxy & LRD & BLAGN \\
\hline
\end{tabular*}
\par
\begingroup
\raggedright\setlength{\parindent}{0pt}
\tablenotetext{\hbox{\normalfont\tiny a}}{Line fluxes are reported in units of $10^{-19}\,\mathrm{erg\,s^{-1}\,cm^{-2}}$, and rest-frame equivalent widths in \AA. For lines with $\text{S/N} < 5$, we report $5\sigma$ upper limits. For \niv\ in DIVER-1035191, we report measured values and uncertainties despite $\text{S/N} \sim 4$.}
\tablenotetext{\hbox{\normalfont\tiny b}}{The DIVER IDs of these five N-emitters match
their JADES DR5 IDs.}
\par\endgroup
\end{minipage}
\end{table*}

\subsection{DIVER N-emitter Sample} \label{sec:n-emitter-sample}

Within the DIVER UV-line sample, we identify five N-emitters: DIVER-1010260, DIVER-1020514, DIVER-1035191, DIVER-1087388, and DIVER-1217707 (Figure~\ref{fig:spec}). 
Four sources exhibit \niv\ emission at $\mathrm{S/N}\geq5$, while DIVER-1035191 shows \niv\ emission at $4<\mathrm{S/N}<5$. \niii\ is detected in three sources.
The rest-UV metal emission-line measurements for these N-emitters are summarized in Table~\ref{tab:n-emitter-sample}.

The five DIVER N-emitters comprise two galaxies, two BLAGNs, and one LRD.
DIVER-1020514 and DIVER-1087388 are identified as broad-\ha\ emitters in FRESCO WFSS spectroscopy \citep{Matthee2024ApJ...963..129M,Zhang2026ApJ...997..250Z}. 
DIVER-1217707 also shows a broad \ha\ component near $5\mu\mathrm{m}$, at a resolving power of $\text{R}\sim300$ (see Appendix~\ref{sec:opt-spec}; Figure~\ref{fig:broad-Ha-fits}).
Specifically, DIVER-1087388 is an LRD (first reported as GOODS-N-9771 by \citealt{Matthee2024ApJ...963..129M}); subsequent NIRSpec IFU PRISM observations from JWST GO-5664 \citep{Matthee2024jwst.prop.5664M} revealed a characteristic V-shaped continuum, broad Balmer lines, narrow \oiii, and prominent \feii\ emission \citep{Torralba2026AandA...707A..75T}. 
For DIVER-1020514, broad \ha\ is also detected in the EMERALD G395M spectrum. Both DIVER-1020514 and DIVER-1217707 show blue rest-UV-to-optical continua in their DIVER PRISM spectra and are therefore classified as broad-line AGNs.
In contrast, DIVER-1010260 and DIVER-1035191 show no broad Balmer emission in the available data.
Although H$\alpha$ in DIVER-1010260 (JADES-GN-z8-0-LA in \citealt{Witstok2025MNRAS.536...27W}) falls outside the available NIRSpec and NIRCam wavelength coverage, previous analyses find no evidence for an AGN and favor stellar photoionization as the origin of its emission-line spectrum \citep{Witstok2025MNRAS.536...27W,Navarro-Carrera2025ApJ...993..194N}.
DIVER-1035191 is dominated by extended emission across the available imaging bands.
We therefore classify DIVER-1010260 and DIVER-1035191 as star-forming galaxies.
None of the five N-emitters has a counterpart in the 2~Ms Chandra Deep Field-North catalog \citep{Xue2016ApJS..224...15X}.
The blue continua and X-ray non-detections of the two BLAGNs resemble those of ``little blue dots'' \citep[LBDs;][]{Geris2026arXiv260621614G,Brazzini2026A&A...713A.332B}.

\begin{figure}[htbp]
\centering
\includegraphics[width=\linewidth]{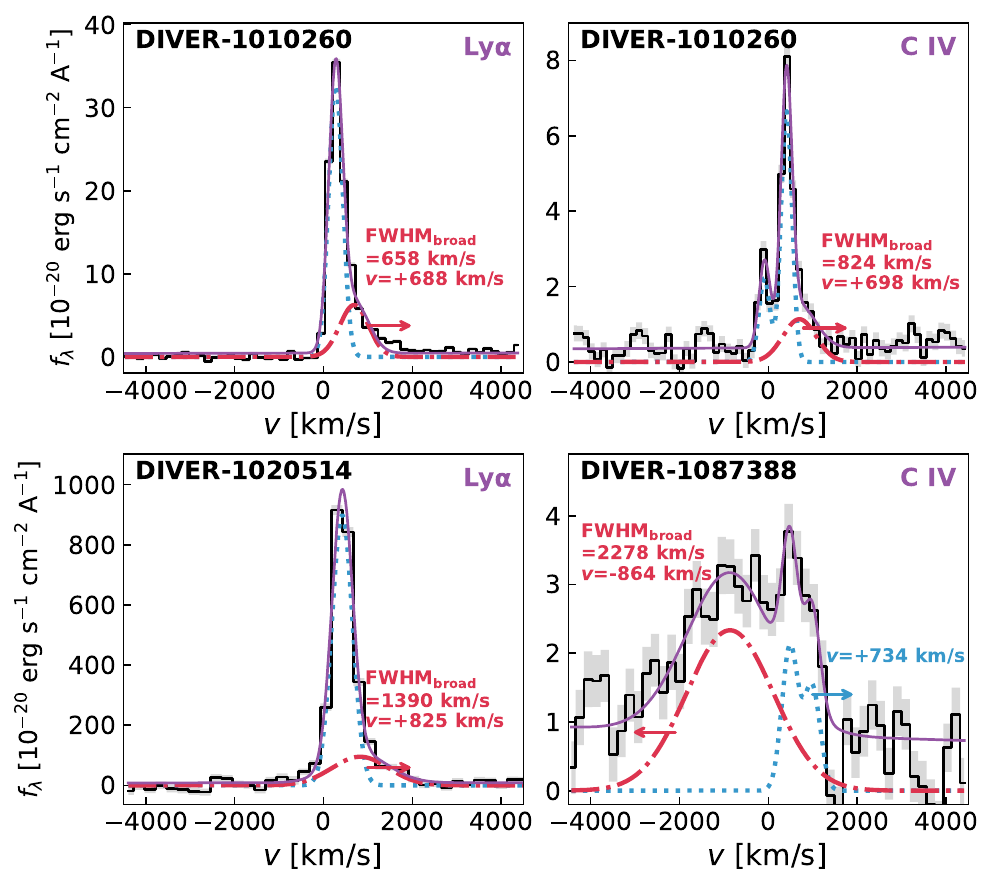}
\caption{Broad-component fits to UV emission lines, shown in velocity space for Ly$\alpha$ in DIVER-1010260 and DIVER-1020514 and for the \civ$\,\lambda\lambda1548,1550$ doublet in DIVER-1010260 and DIVER-1087388.
Black step curves and gray shading show observed fluxes and $1\sigma$ uncertainties. Curves denote total fits (purple), narrow components (blue dotted), and broad components (red dash-dotted). Annotations state velocity offsets and FWHMs.}
\label{fig:civ-broad}
\end{figure}

Finally, we search for broad components in \lya\ and the rest-UV metal lines by comparing narrow-only and narrow-plus-broad models.
A broad component is deemed statistically significant when $\Delta\text{BIC} \equiv \text{BIC}_{\text{broad+narrow}} - \text{BIC}_{\text{narrow}} < -6$. 
Broad \civ\ emission is significantly detected in DIVER-1010260 and DIVER-1087388, while broad \lya\ components are identified in DIVER-1010260 and DIVER-1020514 (Figure~\ref{fig:civ-broad}).
The broad \civ\ components are each modeled as a single Gaussian representing the blended doublet.
In DIVER-1010260, the broad \civ\ component has $\mathrm{FWHM}_{\mathrm{broad}} = 824 \pm 335\,\mathrm{km\,s}^{-1}$ and a velocity offset of $v_{\mathrm{broad}} = +698 \pm 261\,\mathrm{km\,s}^{-1}$ relative to systemic.
Its broad \lya\ component has $\mathrm{FWHM}_{\mathrm{broad}} = 658 \pm 149\,\mathrm{km\,s}^{-1}$ and $v_{\mathrm{broad}} = +688 \pm 73\,\mathrm{km\,s}^{-1}$, consistent with the velocity offset of broad \civ.
In DIVER-1020514, the broad \lya\ component has $\mathrm{FWHM}_{\mathrm{broad}} = 1390 \pm 277\,\mathrm{km\,s}^{-1}$ and $v_{\mathrm{broad}} = +825 \pm 132\,\mathrm{km\,s}^{-1}$.
In DIVER-1087388, the broad \civ\ feature has $\text{FWHM}_{\text{broad}} = 2278 \pm 468\,\text{km\,s}^{-1}$ with $v_{\text{broad}} = -864 \pm 149\,\text{km\,s}^{-1}$, whereas its narrow \civ\ doublet is redshifted by $v_{\text{narrow}} = +734 \pm 57\,\text{km\,s}^{-1}$.
\feii-emitting LRD spectra show no comparably strong iron feature near \civ\,$\lambda1549$, making \feii\ unlikely to dominate the fitted broad component \citep{Labbé2024arXiv241204557L,Torralba2026AandA...707A..75T}.
No broad \lya\ component is robustly detected in DIVER-1087388, although the low S/N (also see Figure~\ref{fig:lya-wing}) precludes a meaningful comparison with the broad \civ\ kinematics.

\section{Results and Analysis} \label{sec:results}

Having defined the N-emitter sample, we now investigate whether these spectroscopically heterogeneous sources share a common physical state.
We characterize their electron densities, abundance patterns, and ionizing sources, and then relate these nebular properties to rest-UV morphology, recent star formation, and the incidence of N-emitters within the parent sample.

\subsection{UV Doublets Reveal Dense Ionized Gas} \label{sec:n_e}

We constrain the electron density using the density-sensitive \niv$\,\lambda\lambda1483,1486$ and \ciii$\,\lambda\lambda1907,1909$ doublet ratios, adopting $T_{\rm e}=2\times10^4$~K as the fiducial electron temperature.
The ratio-density relations are calculated with \texttt{PyNeb} \citep{Luridiana2015A&A...573A..42L}.
To ensure that the doublets are spectrally resolved, we retain only features with distinct peaks at both component wavelengths and at least one intervening pixel of lower flux.

\begin{figure*}[htbp]
\centering
\includegraphics[width=0.82\textwidth]{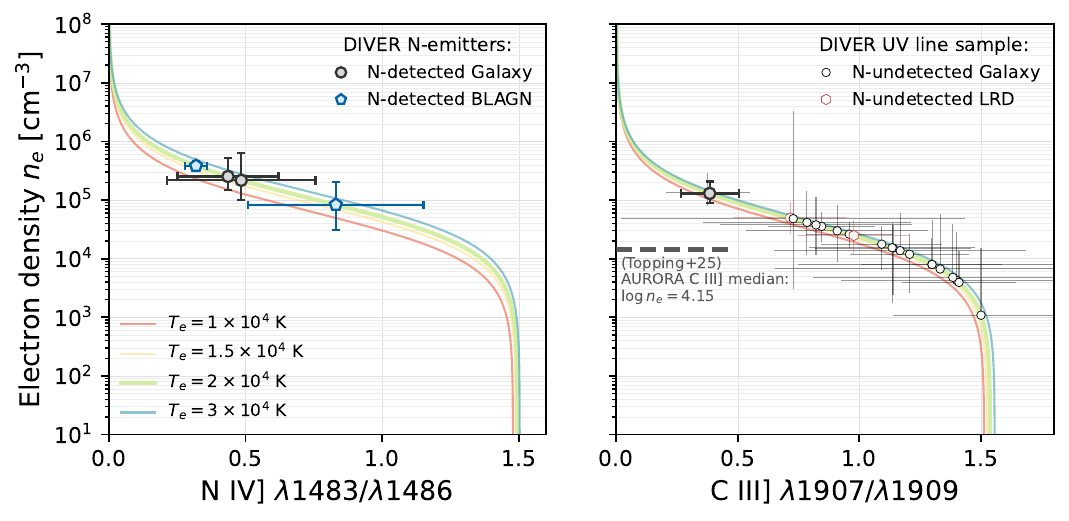}
\caption{Electron-density constraints based on rest-frame UV \niv$\,\lambda1483/\lambda1486$ and \ciii$\,\lambda1907/\lambda1909$ doublet ratios. The colored curves show the theoretical doublet-ratio predictions at electron temperatures of $T_e=1.0\times10^4$, $1.5\times10^4$, $2.0\times10^4$, and $3.0\times10^4$ K using the \texttt{PyNeb} code. The DIVER N-emitters occupy the high-density regime, with densities broadly consistent between the \niv\ and \ciii\ diagnostics.}
\label{fig:density}
\end{figure*}

DIVER-1010260 has $\log(n_{\rm e}/{\rm cm^{-3}})=5.4^{+0.3}_{-0.2}$ from the resolved \niv\ doublet, consistent with the independent \ciii-based estimate of $5.1^{+0.2}_{-0.2}$.
The \niv\ doublets in DIVER-1020514 and DIVER-1035191 yield $\log(n_{\rm e}/{\rm cm^{-3}})=5.6^{+0.1}_{-0.1}$ and $5.3^{+0.5}_{-0.3}$, respectively.
DIVER-1217707 has a lower inferred density of $\log(n_{\rm e}/{\rm cm^{-3}})=4.9^{+0.4}_{-0.4}$ from the same diagnostic.
Only sources with doublet ratios in the density-sensitive regime are shown in Figure~\ref{fig:density}.
The N-emitters with finite density constraints lie at the high-density end of the DIVER UV-line sample.
The \ciii-based density of DIVER-1010260 is approximately $0.9$ dex above both the DIVER \ciii\ sample median of $\log(n_{\rm e}/{\rm cm^{-3}})=4.2$ and the AURORA median of $4.15$ reported by \citet{Topping2025MNRAS.541.1707T}.
The DIVER N-emitters therefore probe the dense tail among the highly ionized gas in typical high-redshift galaxies. 
This conclusion is insensitive to the assumed temperature: varying $T_{\rm e}$ from $10^4$ to $3\times10^4$~K changes the inferred \niv\ and \ciii\ densities by at most 0.34 and 0.15~dex.

\subsection{Chemical Abundance} \label{sec:abundance}

\subsubsection{Oxygen Abundance} \label{sec:O/H}

We estimate the gas-phase oxygen abundances of the five N-emitters using rest-optical emission lines. 
For DIVER-1020514, DIVER-1035191 and DIVER-1217707, we adopt the O3 calibration of \citet{Sanders2026ApJ..1003..228S}, defined as
O3 = \oiii$\,\lambda5007$/\hb.
For DIVER-1010260, its exceptionally large O3 ratio exceeds the valid turnover of this calibration; we therefore employ
O2 = \oii$\,\lambda\lambda3727,3729$/\hb\ instead. 
Because its measured line ratio of \hg/\hb\ = $0.83\pm0.18$ exceeds the intrinsic Case-B value ($\simeq0.47$), no positive dust attenuation is inferred, and no dust correction is applied. 
Details of the spectral fitting and abundance calculations are presented in Appendix~\ref{sec:opt-spec}.

For DIVER-1087388, we adopt $12+\log(\mathrm{O/H}) \sim 7.4$ from \citet{Torralba2026AandA...707A..75T}\footnote{No formal uncertainty for $12+\log(\mathrm{O/H})$ was provided in \citet{Torralba2026AandA...707A..75T}.}, which was derived from \oiii$\,\lambda5007/{\rm H}\beta_{\rm narrow}\approx5$ by estimating narrow \hb\ from \hg\ under Case-B recombination and zero attenuation.

The resulting oxygen abundances are
$12+\log(\mathrm{O/H})=7.75^{+0.24}_{-0.24}$,
$7.47^{+0.14}_{-0.14}$, 
$7.91^{+0.14}_{-0.20}$, 
$\sim7.4$, and
$7.86^{+0.16}_{-0.17}$
for DIVER-1010260, DIVER-1020514, DIVER-1035191, DIVER-1087388 and DIVER-1217707, respectively.
The reported uncertainties incorporate both line measurement errors and the intrinsic calibration scatter from \citet{Sanders2026ApJ..1003..228S}. 
These metallicities span approximately $Z \simeq 0.05\text{--}0.17\,Z_\odot$.

\begin{figure*}[htbp]
\centering
\includegraphics[width=\textwidth]{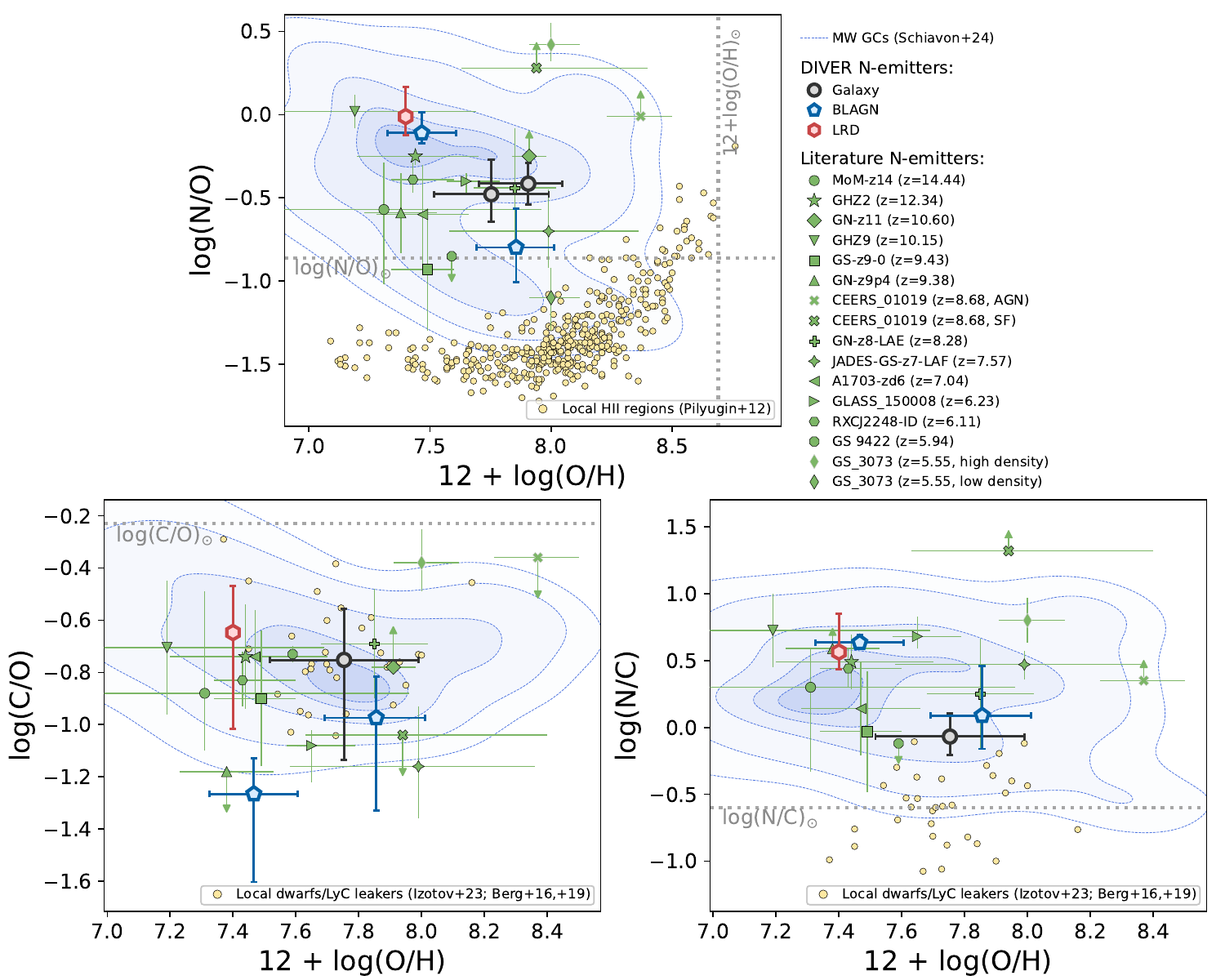}
\caption{Chemical abundance of the DIVER N-emitters. Large markers denote DIVER N-emitters, green markers represent high-$z$ literature N-emitters compiled by \citet{Ji2026MNRAS.545f2110J}, and yellow points show local H~\textsc{ii} regions \citep{Pilyugin2012MNRAS.424.2316P}, dwarf galaxies, and LyC leakers \citep{Berg2016ApJ...827..126B, Berg2019ApJ...878L...3B, Izotov2023MNRAS.522.1228I}. 
Blue dashed contours show local globular clusters (5, 16, 50, 84, and 95\%; \citealt{Schiavon2024MNRAS.528.1393S}).
The gray dashed lines indicate the solar abundance ratios. At fixed oxygen abundance, N-emitters exhibit strongly elevated N/O and N/C ratios compared to typical local low-metallicity systems, without a corresponding enhancement in C/O.}
\label{fig:n-abundance}
\end{figure*}

\begin{table*}[t]
\centering
\scriptsize
\renewcommand{\arraystretch}{1.2}
\setlength{\tabcolsep}{3pt}
\caption{Nebular density and chemical abundances of the DIVER N-emitters.}
\label{tab:chemical-abundances}
\begin{tabular*}{\textwidth}{@{\extracolsep{\fill}}c c c c c c c c@{}}
\hline
\hline
\rule[-1ex]{0pt}{3ex}DIVER ID & \multicolumn{2}{c}{$\log(n_{\rm e}/{\rm cm}^{-3})$} & $\log(\mathrm{N/O})$ & $\log(\mathrm{C/O})$ & $\log(\mathrm{N/C})$ & \multicolumn{2}{c}{$12+\log(\mathrm{O/H})$} \\
\cline{2-3}\cline{7-8}
\rule[-1ex]{0pt}{3ex} & \ion{N}{4}]-based & \ion{C}{3}]-based & & & & Value & Calibration \\
\hline
1010260 & $5.4^{+0.3}_{-0.2}$ & $5.1^{+0.2}_{-0.2}$ & $-0.48^{+0.21}_{-0.17}$ & $-0.75^{+0.19}_{-0.38}$ & $-0.07^{+0.17}_{-0.14}$ & $7.75^{+0.24}_{-0.24}$ & O2 (S26\textsuperscript{\normalfont a}) \\
1020514 & $5.6^{+0.1}_{-0.1}$ & \nodata & $-0.11^{+0.12}_{-0.06}$ & $-1.27^{+0.14}_{-0.34}$ & $0.63^{+0.06}_{-0.03}$ & $7.47^{+0.14}_{-0.14}$ & O3 (S26) \\
1035191 & $5.3^{+0.5}_{-0.3}$ & \nodata & $-0.41^{+0.12}_{-0.12}$ & \nodata & \nodata & $7.91^{+0.14}_{-0.20}$ & O3 (S26) \\
1087388 & \nodata & \nodata & $-0.01^{+0.18}_{-0.11}$ & $-0.65^{+0.18}_{-0.37}$ & $0.56^{+0.29}_{-0.13}$ & $\sim7.40$ & Adopted from T26\textsuperscript{\normalfont b} \\
1217707 & $4.9^{+0.4}_{-0.4}$ & \nodata & $-0.80^{+0.24}_{-0.21}$ & $-0.97^{+0.16}_{-0.35}$ & $0.09^{+0.37}_{-0.25}$ & $7.86^{+0.16}_{-0.17}$ & O3 (S26) \\
\hline
\end{tabular*}
\begingroup
\raggedright
\tablenotetext{\hbox{\normalfont\tiny a}}{S26: \citet{Sanders2026ApJ..1003..228S}.\hspace{1.5em}\textsuperscript{\normalfont b}T26: \citet{Torralba2026AandA...707A..75T}.}
\endgroup
\end{table*}

\subsubsection{Nitrogen and Carbon Abundances} \label{NCO-abundance}

We infer ionic nitrogen and carbon abundances from rest-frame UV collisionally excited lines using \texttt{PyNeb}. Emissivities are calculated over $10^{4}\leq T_{\rm e}/{\rm K}\leq3\times10^{4}$ and $3\leq\log(n_{\rm e}/{\rm cm^{-3}})\leq6$, extending below typical \ciii-based densities \citep{Topping2025MNRAS.541.1707T} and encompassing our high-density measurements. For any two ions, the ionic abundance ratio is calculated as $X^{i+}/Y^{j+}=[F(X^{i+})/\epsilon(X^{i+})]/[F(Y^{j+})/\epsilon(Y^{j+})]$, where $F$ and $\epsilon$ denote the total line flux and emissivity of the relevant multiplet.

For N/O (top panel of Figure~\ref{fig:n-abundance}), we assume that oxygen is dominated by $\mathrm{O}^{2+}$ and that relative ionization correction factors (ICFs) for unobserved nitrogen and oxygen stages are negligible. 
We then obtain
\begin{equation}
\begin{split}
\frac{\mathrm{N}}{\mathrm{O}}
&\approx
\frac{\mathrm{N}^{2+}+\mathrm{N}^{3+}}{\mathrm{O}^{2+}}
\\
&=
\frac{F(\text{\niii})/\epsilon(\text{\niii}) + F(\text{\niv})/\epsilon(\text{\niv})}
{F(\text{\uvoiii})/\epsilon(\text{\uvoiii})}.
\end{split}
\label{eq:no-ionic}
\end{equation}

Both nitrogen stages are detected in DIVER-1020514 and DIVER-1087388. 
For DIVER-1035191, we use the measured \niv\ flux despite its $\mathrm{S/N}<5$.
For DIVER-1010260 and DIVER-1217707, where \niii\ is not robustly detected, we evaluate Eq.~\ref{eq:no-ionic} using the measured \niii\ flux and its $\pm1\sigma$ excursions to derive N/O and its associated uncertainty.

Similar approximations have been adopted for high-redshift N-emitters \citep[e.g.,][]{MarquesChaves2024A&A...681A..30M, Castellano2024ApJ...972..143C, Napolitano2025ApJ...989...75N}. 
This approximation requires caution if $\mathrm{O}^{+}$ or $\mathrm{O}^{3+}$ contributes significantly or if the \niv\ and \uvoiii\ emitting zones have different electron temperatures \citep{Ji2024MNRAS.535..881J}. 
We therefore interpret $(\mathrm{N}^{2+}+\mathrm{N}^{3+})/\mathrm{O}^{2+}$ as an ionic proxy for N/O rather than a fully ICF-corrected elemental abundance.

For C/O (bottom-left panel of Figure~\ref{fig:n-abundance}), we report the ionic abundance ratio as a proxy for the elemental abundance, 
$\mathrm{C/O}\approx\mathrm{C}^{2+}/\mathrm{O}^{2+}=[F(\text{\ciii})/\epsilon(\text{\ciii})]/[F(\text{\uvoiii})/\epsilon(\text{\uvoiii})]$.
Since \ciii\ falls in a detector gap for DIVER-1035191, we do not derive carbon-related abundance ratios or include this source in subsequent analyses requiring this line.
As an empirical check, DIVER-1010260 has detections of both \oii\ and \oiii\ (see Figure~\ref{fig:oxygen-abundance-fits}), giving $\log \mathrm{O32}=1.17$. Using the $Z=0.1\,Z_\odot$ calibration of \citet{Berg2019ApJ...874...93B}, we infer $\mathrm{ICF(C)}\simeq1.07$, corresponding to an increase of only $0.03$ dex in $\log(\mathrm{C/O})$. 
Similarly small corrections are inferred for CEERS-1019 and GHZ2, with $\mathrm{ICF(C/O)}=1.1$ and 1.2, respectively \citep{MarquesChaves2024A&A...681A..30M,Castellano2024ApJ...972..143C}.
However, the correction depends on the ionization parameter and ionizing spectrum: for RXCJ2248-ID, \citet{Topping2024MNRAS.529.3301T} adopt $\mathrm{ICF(C/O)}=2.09$, increasing $\log(\mathrm{C/O})$ by $0.32$ dex.
Because these quantities are not independently constrained for every source, particularly the BLAGNs and LRD, we do not impose a model-dependent ICF and interpret the ionic ratio as a C/O proxy, which may underestimate C/O in sources with strong nebular \civ\ emission.

For N/C (bottom-right panel of Figure~\ref{fig:n-abundance}), we assume that the two observed stages dominate both elements and calculate
$\mathrm{N/C}\approx(\mathrm{N}^{2+}+\mathrm{N}^{3+})/(\mathrm{C}^{2+}+\mathrm{C}^{3+})$ from \niii, \niv, \ciii, and \civ. 
Summing adjacent stages reduces, but does not eliminate, sensitivity to unobserved ions. For DIVER-1010260 and DIVER-1087388, we include only the narrow \civ\ component. This estimate requires additional caution because \civ\ is resonant and may be modified by absorption and scattering or contaminated by stellar-wind and AGN emission. These effects introduce a systematic uncertainty not included below. 
For sources without robust \niii\ detections, we use the measured \niii\ fluxes and their uncertainties, as for N/O.

At each $T_{\rm e}$--$n_{\rm e}$ grid point, line-flux uncertainties are propagated through Monte Carlo sampling. 
We adopt the median of the grid-point medians and the full uncertainty envelope across the grid, incorporating both measurement errors and the adopted $T_{\rm e}$--$n_{\rm e}$ range. 
The resulting abundance ratios are summarized in Table~\ref{tab:chemical-abundances}.
As shown in Figure~\ref{fig:n-abundance}, all five N-emitters exhibit super-solar N/O, while the four sources with carbon constraints also show super-solar N/C and sub-solar C/O.
Their N/O ratios are approximately 0.7--1.5 dex above those of local \ion{H}{2} regions at similar O/H.
Their N/C ratios are also elevated relative to local metal-poor dwarfs and LyC leakers, whereas C/O is broadly comparable. 
These abundance patterns broadly resemble those of high-redshift N-emitters.

\subsubsection{Comparison with Local Globular Clusters} \label{sec:gc-comparison}

Ancient Milky Way globular clusters (GCs), with ages of order 12~Gyr and turnoff masses of $\sim0.8\,M_\odot$, preserve stellar records of early chemical enrichment.
Their light-element abundance variations are present even among unevolved stars, indicating an inherited chemical component that motivates comparison with nitrogen-rich gas at high redshift \citep{Gratton2019A&ARv..27....8G}.
We construct a comparison sample of GC stars in the Milky Way from the SDSS APOGEE DR17 catalog of \citet{Schiavon2024MNRAS.528.1393S}.
The stellar C, N, and O abundances are derived primarily from photospheric CO, CN, and OH absorption features in the H band, respectively.
We restrict the surface-gravity range to exclude the most evolved red giants and reduce the effects of stellar mixing.
The resulting sample provides the empirical GC abundance distributions shown in Figure~\ref{fig:n-abundance}; selection details and contour construction are described in Appendix~\ref{app:gc-sample}.

The DIVER N-emitters broadly overlap the empirical GC locus in all three abundance planes, preferentially occupying its N-rich side.
At sub-solar O/H, their elevated N/O and N/C place them above the ordinary star-forming sequence, while these ratios and their normal-to-sub-solar C/O overlap the abundance patterns of N-rich GC stars.
This pattern qualitatively matches enrichment by CNO-cycle-processed material, whereby C and O are converted into $^{14}$N during high-temperature hydrogen burning. 
The overlap suggests that the nitrogen-emitting gas may have undergone enrichment processes similar to those recorded in N-rich GC stars.
This chemical similarity lends support to the previously proposed connection between N-emitters and proto-GC formation.

Taken together, the elevated N/O, accompanied by elevated N/C without enhanced C/O where measured, suggests CNO-processed enrichment and resembles the abundance patterns of N-rich GC stars.

\begin{figure*}[htbp]
\centering
\includegraphics[width=\textwidth]{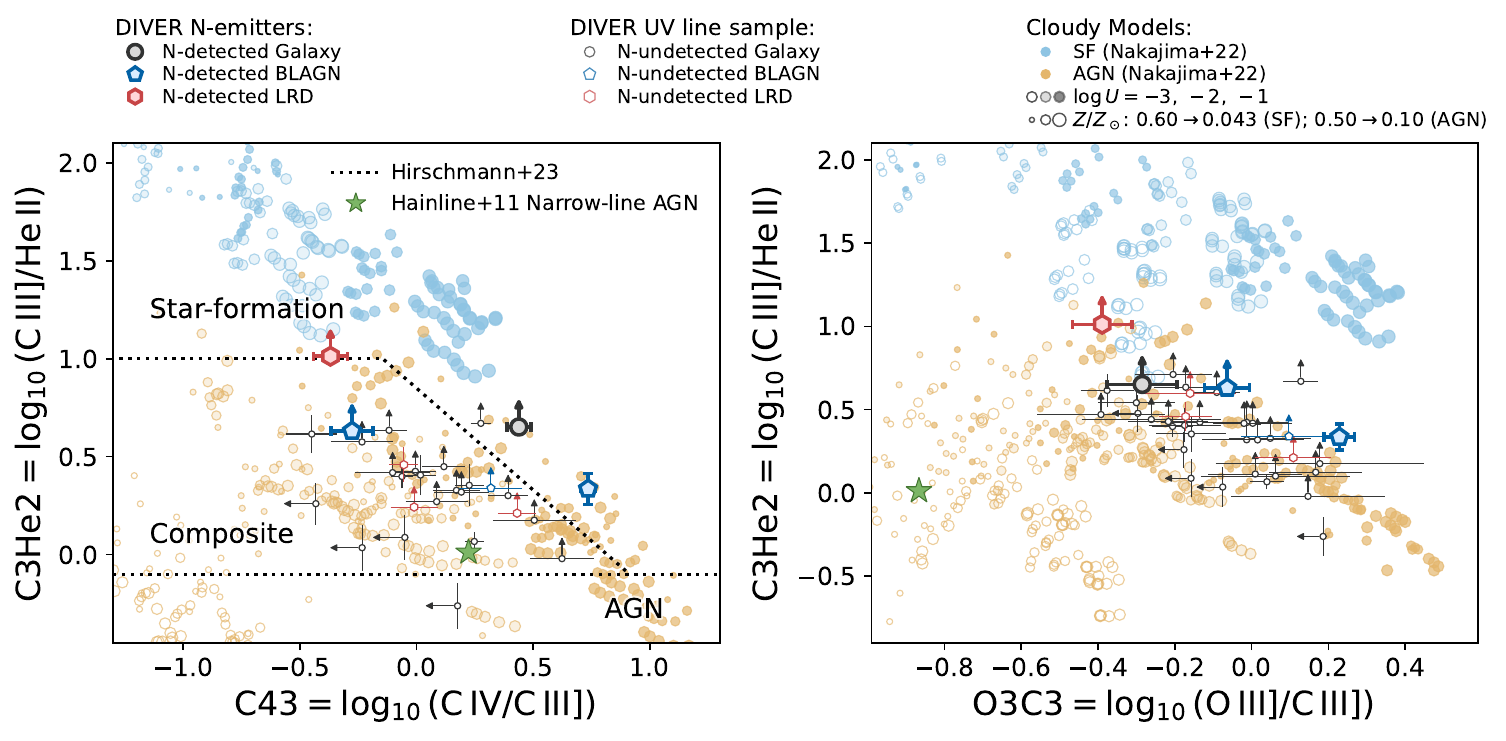}
\caption{Rest-frame UV line-ratio diagnostics for the DIVER N-emitters and parent UV-line sample. \textbf{Left:} C43-C3He2 diagram, with dotted lines marking the star-forming, composite, and AGN regions defined by \citet{Hirschmann2023MNRAS.526.3610H}. \textbf{Right:} O3C3-C3He2 diagram. Large markers denote the N-emitters, while small open markers represent the parent sample. Blue and orange points show the SF and AGN photoionization models of \citet{Nakajima2022MNRAS.513.5134N}, respectively. For the model points, marker size increases with decreasing metallicity, while progressively filled markers indicate increasing $\log U$. Green stars show the $z\sim2$--3 narrow-line AGN composite of \citet{Hainline2011ApJ...733...31H}.}
\label{fig:uv-diagnostics}
\end{figure*}

\subsection{UV Line Diagnostics: a Hard Ionizing Field is Required} 
\label{sec:uv-diag}

Because \niv\ ($\geq 47.4$ eV) can originate from either hard stellar radiation fields or AGN photoionization and is intrinsically sensitive to nitrogen enrichment, we distinguish between these ionizing mechanisms using UV line-ratio diagnostics involving C, O, and He transitions. 
Specifically, we analyze the DIVER N-emitters and parent UV-line sample within the C43-C3He2 and O3C3-C3He2 diagnostic planes, defined as C43$=\log$(\civ/\ciii),
O3C3$=\log$(\uvoiii/\ciii), and
C3He2$=\log$(\ciii/\heii).

In Figure~\ref{fig:uv-diagnostics}, we compare measurements for the four N-emitters with \ciii\ detections with the star-forming (SF) and AGN photoionization models of \citet{Nakajima2022MNRAS.513.5134N}, extended to high gas densities up to $\log(n_{\rm H}/{\rm cm^{-3}}) = 6$.
The SF models adopt metal-enriched BPASS binary stellar populations with ages of 1 and 10~Myr and IMF upper-mass limits of 100 and $300\,M_\odot$.
The adopted grid spans gas-phase metallicities of $Z/Z_\odot = [0.043, 0.06, 0.12, 0.30, 0.60]$ for SF models and $Z/Z_\odot = [0.1, 0.2, 0.5]$ for AGN models, ionization parameters of $\log U = [-3, -2, -1]$, and gas densities of $\log(n_{\rm H}/{\rm cm^{-3}}) = [2, 3, 4, 5, 6]$. 
As shown in Figure~\ref{fig:uv-diagnostics}, model marker sizes increase toward lower metallicities, while open, lightly filled, and solid symbols indicate progressively higher ionization parameters. 
We additionally overlay the empirical demarcation boundaries of \citet{Hirschmann2023MNRAS.526.3610H}, derived from synthetic nebular emission of cosmological simulations. 
For the observed sample, only narrow-line components are used in these nebular diagnostics. 
To retain scientific information from moderately significant features without altering our formal line-detection or sample-selection thresholds, we plot measured fluxes and uncertainties for lines detected at $\text{S/N} \ge 4$, while adopting $5\sigma$ upper limits otherwise.

In the C43-C3He2 diagram, three of the N-emitters, the LRD, one BLAGN (DIVER-1020514),  and one galaxy (DIVER-1010260), fall within the SF-dominated region defined by \citet{Hirschmann2023MNRAS.526.3610H}, whereas DIVER-1217707 lies in the composite zone. 
Comparison with the \citet{Nakajima2022MNRAS.513.5134N} photoionization grids indicates that a hard ionizing field is central to the UV-line properties of the DIVER N-emitters, although its origin differs among the four objects. For the BLAGN DIVER-1020514, which is the only N-emitter with significantly detected \heii\ among the four N-emitters included in these diagnostic diagrams, only low-metallicity, high-$U$ AGN models simultaneously reproduce its positions in both diagnostic diagrams. 
By contrast, the C3He2 lower limits of the LRD DIVER-1087388 and the BLAGN DIVER-1217707 remain consistent with the SF grids in both panels, demonstrating that a sufficiently hard stellar radiation field can account for their narrow-line ratios. 
DIVER-1010260 requires still more extreme ionizing conditions: although its O3C3 constraint is compatible with stellar models, its C43 ratio lies beyond the SF grid even at the highest ionization parameter considered, $\log U=-1$. 
Its strong \civ/\ciii\ therefore requires an ionizing spectrum harder than those represented by the adopted stellar models.
UV line ratios of the N-emitters also differ from those of the UV-selected narrow-line AGN composite of \citet{Hainline2011ApJ...733...31H}.

Most objects in the parent UV-line sample likewise have only lower limits on C3He2 because \heii\ is undetected. These limits commonly overlap both the SF and AGN grids and therefore provide little discriminatory power on their own; selecting only significant \heii\ detections would instead preferentially retain objects with low C3He2 and bias the comparison toward AGN-like ratios. Figure~\ref{fig:uv-diagnostics} thus indicates that hard ionizing radiation is a recurring feature of the N-emitter population, while its ionizing source is not universal: AGN photoionization is required for DIVER-1020514 within the adopted grids, stellar photoionization remains sufficient for the LRD and DIVER-1217707, and DIVER-1010260 requires a spectrum harder than the modeled stellar populations.

\subsection{Compact Hosts Undergoing Recent Starbursts} \label{sec:host-galaxy}

\subsubsection{Rest-UV Luminosities and Sizes} \label{sec:r_e}

As shown in Figure~\ref{fig:m1500-re}, the five N-emitters span $-20.6\lesssim M_{1500}\lesssim-19.3$ (see Appendix~\ref{app:M1500+re} for measurement details).
DIVER-1010260 is unresolved with $r_e<0.14$~kpc, while DIVER-1020514, DIVER-1035191, DIVER-1087388, and DIVER-1217707 have $r_e=0.16\pm0.01$, $0.56^{+0.04}_{-0.07}$,$0.23\pm0.02$, and $0.29\pm0.04$~kpc. 
The relatively large size of DIVER-1035191 reflects its two-clump morphology, comprising a blue and a red component (see Figure~\ref{fig:spec}).
As the nitrogen emission cannot be attributed to either component, the measured $r_e$ characterizes the combined system rather than the individual emitting component.
The remaining four N-emitters lie within approximately the most compact half of the parent UV-line sample.
Despite exhibiting N/O and N/C ratios and rest-UV line equivalent widths comparable to those of well-studied N-emitters, the DIVER systems are less extreme in morphology and luminosity.
In particular, the four resolved objects have UV effective radii larger than the $\sim20$--120~pc reported for the ultracompact systems GN-z11 \citep{Tacchella2023ApJ...952...74T}, GN-z9p4, GHZ2, and RXCJ2248-ID.
However, their sizes are closer to the median effective radius of $\simeq215$~pc of the compact JADES population, whose stacked spectra also show elevated N/O \citep{Thakurdesai2026arXiv261103799T}.
Their UV luminosities are also, as a group, fainter than those of these benchmark objects and lie within the broader $M_{\rm UV}\sim-22$ to $-16$ range spanned by the N-emitters identified in the DAWN JWST Archive (DJA) by \citet{Morel2026A&A...710A.321M}.
Nitrogen enhancement is therefore associated with relatively compact UV emission in DIVER but is not confined to exceptionally luminous, ultracompact systems.

\begin{figure}[htbp]
\centering
\includegraphics[width=\linewidth]{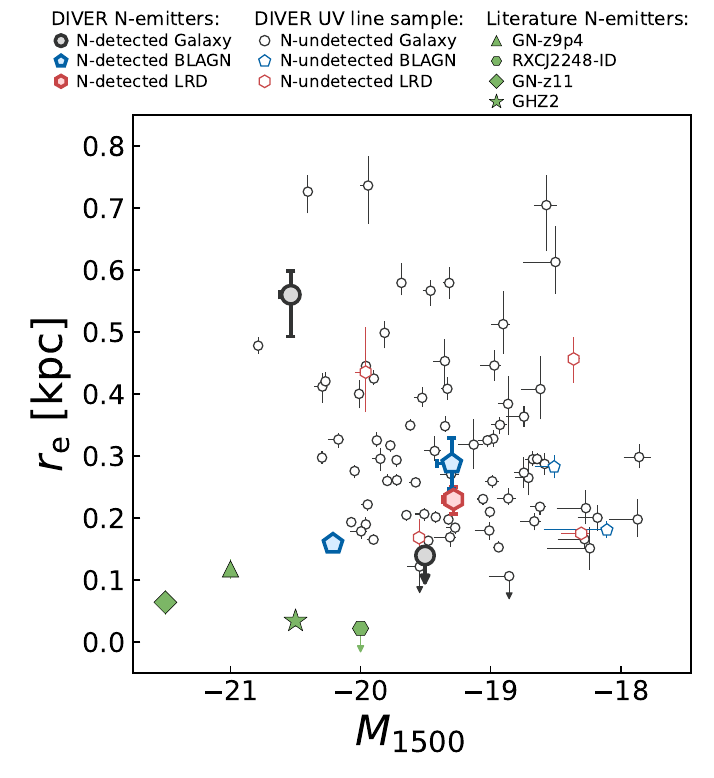}
\caption{Rest-frame UV size versus luminosity for DIVER N-emitters (large symbols) and the parent UV-line sample (small open symbols). Green markers denote literature N-emitters.}
\label{fig:m1500-re}
\end{figure}

\begin{figure*}[!t]
\centering
\includegraphics[width=\textwidth]{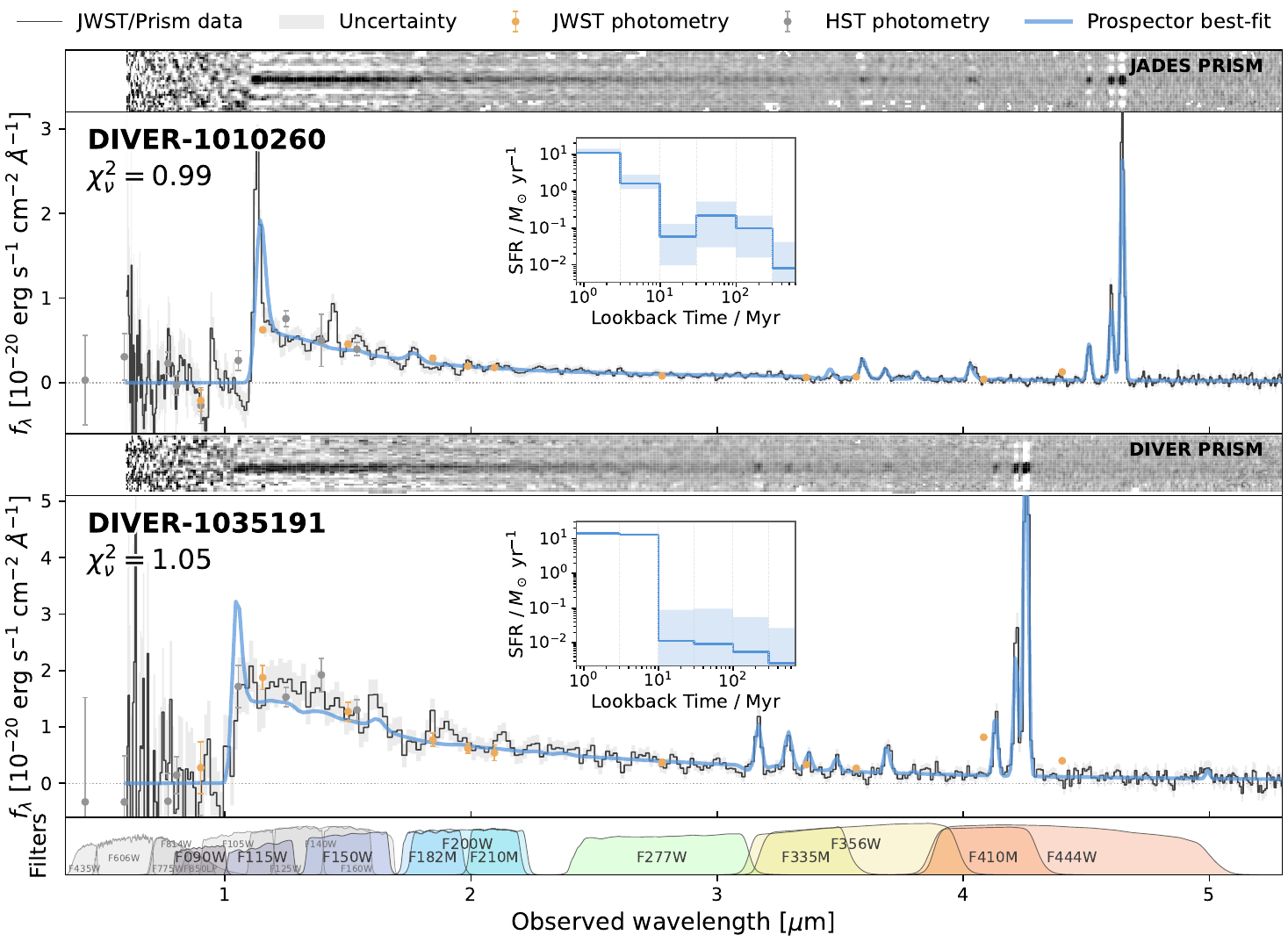}
\caption{\texttt{Prospector} SED fits for the two galaxy N-emitters with JWST/NIRSpec PRISM spectroscopy. The panels show the 2D and scaled 1D spectra, the NIRCam photometry used for spectrophotometric scaling, and the HST photometry reported in JADES DR5.  
Blue curves show the best-fitting spectra, while the insets present the reconstructed non-parametric star-formation histories.}
\label{fig:prospector-sed}
\end{figure*}

\subsubsection{Star-formation Histories from SED Fitting}\label{sec:sfh}

To test whether nitrogen enhancement is associated with a recent burst of star formation and to characterize the underlying stellar-mass assembly, we model the spectral energy distributions (SEDs) of the two N-emitters classified as galaxies.
We exclude the BLAGNs and LRD because potential AGN contamination of their continua prevents robust stellar-population constraints.

The fits use the JADES PRISM spectrum of DIVER-1010260 (JADES NIRSpec ID 1899) and the DIVER PRISM spectrum of DIVER-1035191.
Before fitting, each spectrum is scaled to the JADES DR5 \texttt{KRON\_CONV} photometry as $F_{\lambda,\mathrm{corr}}=10^{a_0}(\lambda/\lambda_0)^{a_1}F_\lambda$, where $a_0$ and $a_1$ are fitted from the photometry-to-spectrum flux ratios in the corresponding NIRCam bands.
Bands with line contributions of 20--50\% and $>50\%$ have their uncertainties inflated by factors of 3 and 5.
The SED fitting is performed on the spectra alone.

The spectra are modeled with \texttt{Prospector} \citep{Johnson2021ApJS..254...22J} and the Flexible Stellar Population Synthesis code \citep[\texttt{FSPS};][]{Conroy2010ApJ...712..833C}.
We adopt a six-bin non-parametric star-formation history (SFH) spanning $[0$--$3,\ 3$--$10,\ 10$--$30,\ 30$--$100,\ 100$--$300,\ 300$--$t_{\rm univ}]$ Myr, with a Student-$t$ continuity prior on adjacent-bin logarithmic SFR ratios, where $t_{\rm univ}$ is the age of the Universe at the system redshift.
We assume a \citet{Kroupa2001MNRAS.322..231K} IMF, with $\log(M_{\rm formed}/M_\odot)=[5,12]$ and $\log(Z_\star/Z_\odot)=[-2,0.6]$. 
Dust attenuation follows \citet{Kriek2013ApJ...775L..16K}, with $\tau_{5500}=[0,6]$ and $\delta=[-2,0.4]$.
Nebular line and continuum emission are included with $Z_{\rm gas}=Z_\star$ and $\log U=[-5,0]$. 
IGM absorption is included, while AGN emission and Ly$\alpha$ are not modeled.
We include a 5\% systematic uncertainty floor together with a free multiplicative noise term.
The grating equivalent widths of \niv, \civ, \uvoiii, \ciii\ and \heii\ enter as Gaussian likelihood terms, with the non-detections treated as one-sided upper limits; \niii\ is excluded because it is absent from the current \texttt{FSPS} line list. Posteriors are sampled with \texttt{dynesty} \citep{Speagle2020MNRAS.493.3132S}.
The surviving stellar mass $M_\star$ is obtained using the \texttt{FSPS} mass-return fraction.

The \texttt{Prospector} fits are shown in Figure~\ref{fig:prospector-sed}.
DIVER-1010260 and DIVER-1035191 have surviving stellar masses of $\log(M_\star/M_\odot)=7.90^{+0.17}_{-0.15}$ and $8.13^{+0.06}_{-0.02}$, respectively.
Both show pronounced recent upturns in their SFHs.
Defining $\mathrm{SFR}_{t}$ as the SFR averaged over the past $t$ Myr, 
DIVER-1010260 has $\mathrm{SFR}_{10}=4.4^{+1.7}_{-0.4}$ and $\mathrm{SFR}_{100}=0.66^{+0.21}_{-0.15}~M_\odot~{\rm yr}^{-1}$;
DIVER-1035191 has $\mathrm{SFR}_{10}=13.5^{+0.4}_{-0.3}$ and $\mathrm{SFR}_{100}=1.38^{+0.08}_{-0.04}~M_\odot~{\rm yr}^{-1}$.
The resulting values of $\log(\mathrm{SFR}_{10}/\mathrm{SFR}_{100})$, approximately 0.8 and 1.0, respectively, place these sources among the more strongly bursting galaxies in the low-mass, high-redshift JADES population studied by \citet{Looser2025A&A...697A..88L}.

\begin{table}[t]
\centering
\scriptsize
\renewcommand{\arraystretch}{1.3}
\setlength{\tabcolsep}{1.5pt}
\caption{Host structure and stellar populations of the DIVER N-emitters.}
\label{tab:host-properties}
\begin{tabular*}{\columnwidth}{@{\extracolsep{\fill}}cccccc@{}}
\hline
\hline
DIVER ID & $M_{1500}$ & $r_e$ & $\log M_\star$ & $\mathrm{SFR}_{10}$ & $\mathrm{SFR}_{100}$ \\
 & (mag) & (kpc) & ($M_\odot$) & ($M_\odot\,\mathrm{yr}^{-1}$) & ($M_\odot\,\mathrm{yr}^{-1}$) \\
\hline
1010260 & -19.50 & $<0.14$ & $7.90^{+0.17}_{-0.15}$ & $4.4^{+1.7}_{-0.4}$ & $0.66^{+0.21}_{-0.15}$ \\
1020514 & -20.21 & $0.16\pm0.01$ & $8.32^{+0.08}_{-0.08}$\textsuperscript{\normalfont a} & \nodata & \nodata \\
1035191 & -20.54 & $0.56^{+0.04}_{-0.07}$ & $8.13^{+0.06}_{-0.02}$ & $13.5^{+0.4}_{-0.3}$ & $1.38^{+0.08}_{-0.04}$ \\
1087388 & -19.28 & $0.23\pm0.02$ & $9.90^{+0.23}_{-0.45}$\textsuperscript{\normalfont a} & \nodata & \nodata \\
1217707 & -19.30 & $0.29\pm0.04$ & $8.23^{+0.28}_{-0.07}$\textsuperscript{\normalfont b} & $13.6^{+3.0}_{-4.8}$\textsuperscript{\normalfont b} & $1.59^{+0.34}_{-0.24}$\textsuperscript{\normalfont b} \\
\hline
\end{tabular*}
\begingroup
\raggedright
\tablenotetext{\hbox{\normalfont\tiny a}}{Adopted from \citet{Ma2026arXiv260115962M}. Used only to determine whether the source falls within the low-metallicity branch of the O3 calibration \citep{Sanders2026ApJ..1003..228S}.}
\tablenotetext{\hbox{\normalfont\tiny b}}{SED-based stellar mass and SFRs assuming that the continuum is entirely stellar (see Appendix~\ref{sec:opt-spec}).}
\endgroup
\end{table}

\subsubsection{Possible Damped Ly$\alpha$ Absorption}

\begin{figure}[!t]
\centering
\includegraphics[width=0.9\columnwidth]{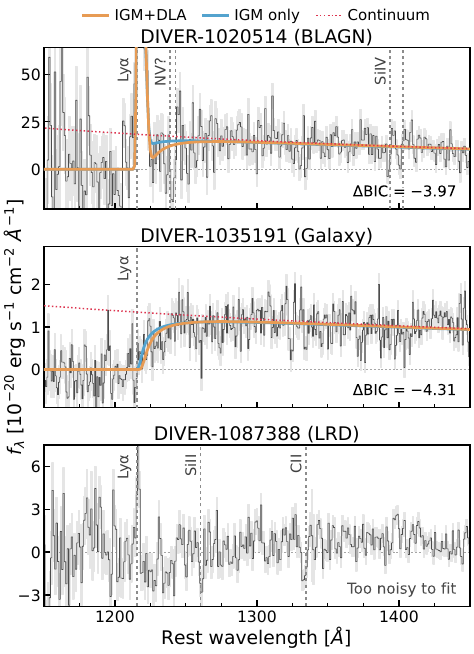}
\caption{Zoomed-in Ly$\alpha$ spectra comparing IGM-only (blue) and IGM+DLA (orange) models. We define $\Delta\mathrm{BIC}\equiv\mathrm{BIC}_{\mathrm{IGM\,only}}-\mathrm{BIC}_{\mathrm{IGM+DLA}}$. The red dotted curves show the continuum. DIVER-1087388 is shown without a fit owing to its low S/N.}
\label{fig:lya-wing}
\end{figure}

Visual inspection reveals possible broad Ly$\alpha$ absorption wings in the BLAGN DIVER-1020514, the LRD DIVER-1087388, and the galaxy DIVER-1035191 (Figure~\ref{fig:lya-wing}). 
To test whether these features require damped Ly$\alpha$ absorption (DLA), we fit each spectrum using \texttt{lymana\_absorption}\footnote{\url{https://github.com/joriswitstok/lymana_absorption}} \citep{Witstok2025Natur.639..897W}. 
We compare a power-law continuum attenuated by the IGM with an otherwise identical model including an additional DLA at the systemic redshift. 
Ly$\alpha$ emission is included where required, and the models are convolved with the instrumental line-spread function and sampled using \texttt{PyMultiNest}.

The low continuum S/N of DIVER-1087388 prevents a meaningful constraint on DLA absorption. 
For DIVER-1020514 and DIVER-1035191, the observed turnovers are adequately reproduced without a DLA. 
We obtain $\Delta\mathrm{BIC}\equiv\mathrm{BIC}_{\mathrm{IGM\,only}}-\mathrm{BIC}_{\mathrm{IGM+DLA}}=-3.97$ and $-4.31$, respectively, favoring the IGM-only models after accounting for the additional model complexity. 
We therefore find no robust evidence for DLA absorption.
One possible explanation is that the hard ionizing fields inferred in Section~\ref{sec:uv-diag} reduce the surrounding neutral fraction, weakening local DLA absorption.

Metal absorption is nevertheless present in these spectra. 
DIVER-1020514 shows the \ion{Si}{4}\,$\lambda\lambda1393,1402$ absorption doublet, while a weak emission excess near \nv\ has a formal significance of only $\sim2\sigma$ and is not considered a detection. 
DIVER-1087388 shows absorption at the positions of \ion{Si}{2}\,$\lambda1260$ and \ion{C}{2}\,$\lambda1334$. 
Deeper spectroscopy is required to confirm the weaker features and constrain their column densities and velocity structure, as well as any associated DLA absorption.

In summary, the DIVER N-emitters have sub-kpc UV sizes, and the two star-forming galaxies show strong recent bursts.
Metal absorption is detected in one BLAGN (DIVER-1020514) and the LRD, but neither shows robust evidence for DLA absorption.

\begin{figure}[htbp]
\centering
\includegraphics[width=\linewidth]{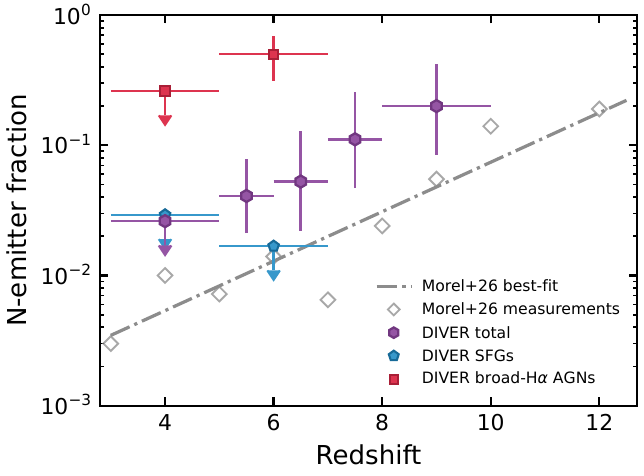}
\caption{Incidence of N-emitters as a function of redshift. 
Purple hexagons show the total DIVER fraction, while blue pentagons and red squares show the fractions among securely classified star-forming galaxies and broad-H$\alpha$ AGNs, respectively. 
Gray diamonds and the dash-dotted line reproduce the measurements and best-fitting evolution of \citet{Morel2026A&A...710A.321M}.}
\label{fig:n-fraction}
\end{figure}

\subsection{Incidence of N-emitters}
\label{sec:n-fraction}

The incidence of N-emitters quantifies how commonly galaxies exhibit strong nitrogen emission and may help constrain the duration of this observable phase. 
Its dependence on redshift and host type can further probe links to galaxy evolution and AGN activity.
We therefore measure the N-emitter incidence across redshift and host type within DIVER.

Because the continua of most DIVER sources are not robustly detected, a uniform selection based on equivalent-width sensitivity is difficult to establish.
We therefore characterize the spectroscopic depth using the median available $5\sigma$ \niii\ flux limit among grating sources with usable nitrogen-line coverage in each redshift bin.
The parent sample includes sources whose local \niii\ limits are at or below this median.
Where a \niii\ limit is unavailable, the corresponding \niv\ upper limit is used instead.
We define the incidence as
\begin{equation}
f_{{\rm N},b} =
\frac{N_{{\rm N\text{-}emitter},b}}
     {N_{{\rm depth},b}},
\end{equation}
where $N_{{\rm depth},b}$ counts all DIVER grating sources satisfying these coverage and depth criteria in bin $b$, including those without detected UV emission lines, and the numerator counts members of the adopted N-emitter sample within this same parent sample.
Uncertainties are central 68\% Jeffreys credible intervals, with 84th-percentile upper limits reported for bins containing no N-emitters.

Figure~\ref{fig:n-fraction} and Table~\ref{tab:n-fraction} show an apparent increase in N-emitter incidence with redshift, from $<3\%$ at $z\in[3,5)$ to approximately 4\%, 5\%, 11\%, and 20\% at $z\in[5,6)$, $[6,7)$, $[7,8)$, and $[8,10)$, respectively.
This trend is qualitatively consistent with \citet{Morel2026A&A...710A.321M}, although our estimates are generally higher; differences in sample selection and line sensitivity limit a direct comparison.
The increasing trend persists when the denominator is selected using a common flux sensitivity threshold across all redshift bins.
We restrict the host-type comparison to $z<7$, where H$\alpha$ coverage allows more reliable classification.
The measured incidence is also higher among broad-H$\alpha$ AGNs than securely classified SFGs, with incidences of approximately 50\% and $<2\%$ at $z\in[5,7)$, respectively.

These results are limited by small-number statistics: each bin at $z\geq6$ contains only one N-emitter, while the broad-H$\alpha$ AGN fraction at $z\in[5,7)$ is based on three detections among six sources.
The apparent trends therefore require confirmation with larger samples.
DIVER also contains marginal N-line candidates with $3\leq\mathrm{S/N}<5$ in both the 1D and 2D spectra (Table~\ref{tab:n-candidates}).
Including these candidates leaves the overall trends qualitatively unchanged but increases the incidence estimates in several bins (Table~\ref{tab:n-fraction}).

\begin{table}[htbp]
\centering
\caption{Marginal N-line candidates with $3\leq\mathrm{S/N}<5$.}
\label{tab:n-candidates}
\fontsize{8}{9.5}\selectfont
\begin{tabular}{ccccc}
\hline\hline
JADES DR5 ID & Line & $z$ & Flux ($10^{-19}$ cgs) & Class \\
\hline
1010816 & \niv  & 6.759 & $2.9\pm0.9$ & LRD \\
        & \niii &       & $2.5\pm0.9$ &     \\
1019532 & \niv        & 4.913 & $4.4\pm1.3$                  & SFG \\
1028761 & \niv        & 6.756 & $4.8\pm1.0$                  & SFG \\
1033813 & \niv        & 6.006 & $3.2\pm0.7$                  & SFG \\
1035339 & \niv        & 5.272 & $3.8\pm1.4$                  & SFG \\
1059720 & \niv        & 9.633 & $6.0\pm2.2$                  & \nodata \\
1066100 & \niv        & 4.763 & $34.3\pm8.1$                 & SFG \\
1066305 & \niii       & 5.286 & $2.7\pm0.7$                  & SFG \\
1078727 & \niii       & 4.214 & $3.1\pm0.9$                  & SFG \\
1087613 & \niii       & 5.238 & $4.0\pm1.3$                  & SFG \\
\hline
\end{tabular}
\end{table}

\begin{table}[htbp]
\centering
\caption{N-emitter incidence as a function of redshift.}
\label{tab:n-fraction}
\begingroup
\fontsize{8}{9.5}\selectfont
\setlength{\tabcolsep}{0pt}
\renewcommand{\arraystretch}{1.1}
\begin{center}
\begin{tabular*}{180pt}{@{}*{3}{>{\centering\arraybackslash}m{60pt}}@{}}
\hline\hline
\noalign{\vskip 1pt}
\multicolumn{1}{@{}c@{}}{\makebox[60pt][c]{Redshift}} &
\multicolumn{1}{@{}c@{}}{\makebox[60pt][c]{$f_{\rm N}$}} &
\multicolumn{1}{@{}c@{}}{\parbox[c]{60pt}{\centering\fontsize{8}{8.5}\selectfont\mbox{$f_{\rm N}$\textsuperscript{\normalfont a}}\\\mbox{(incl. marginal)}}} \\
\noalign{\vskip 1pt}
\hline
\multicolumn{3}{c}{Full sample} \\
$[3,5)$  & $<0.03$ & $0.05^{+0.05}_{-0.03}$ \\
$[5,6)$  & $0.04^{+0.04}_{-0.02}$ & $0.08^{+0.05}_{-0.03}$ \\
$[6,7)$  & $0.05^{+0.08}_{-0.03}$ & $0.11^{+0.09}_{-0.05}$ \\
$[7,8)$  & $0.11^{+0.14}_{-0.06}$ & $0.11^{+0.14}_{-0.06}$ \\
$[8,10)$ & $0.20^{+0.22}_{-0.12}$ & $0.20^{+0.22}_{-0.12}$ \\
\hline
\multicolumn{3}{c}{SFGs} \\
$[3,5)$ & $<0.03$ & $0.06^{+0.06}_{-0.03}$ \\
$[5,7)$ & $<0.02$ & $0.03^{+0.03}_{-0.02}$ \\
\hline
\multicolumn{3}{c}{Broad-\ha\ AGNs} \\
$[3,5)$ & $<0.26$ & $<0.26$ \\
$[5,7)$ & $0.50^{+0.19}_{-0.19}$ & $0.67^{+0.15}_{-0.20}$ \\
\hline
\end{tabular*}
\end{center}
\begingroup
\raggedright
\tablenotetext{\hbox{\normalfont\tiny a}}{This column includes the marginal N-line candidates in Table~\ref{tab:n-candidates}.}
\endgroup
\endgroup
\end{table}

\section{Discussion} \label{sec:discussion}

The five DIVER N-emitters comprise two galaxies, two BLAGNs, and an LRD, extending the study of nitrogen enrichment across different host and ionizing-source classifications.
Spanning $M_{\rm UV}\simeq-20.6$ to $-19.3$, our sample extends detailed rest-UV emission-line studies of N-emitters beyond the UV-bright ($M_{\rm UV}\lesssim-20$) systems predominantly studied previously.
Their inferred N/O ratios lie approximately 0.7--1.5 dex above those of local metal-poor \ion{H}{2} regions at comparable O/H.
The four sources with carbon constraints also exhibit elevated N/C, without a corresponding enhancement in C/O.
Four objects have density measurements indicating $\log(n_{\rm e}/{\rm cm^{-3}})\simeq4.9$--5.6, and all galaxy N-emitters show strong recent increases in star formation.
The UV line diagnostics indicate hard ionizing radiation fields, with stellar and AGN photoionization contributing differently among the sources.
These results connect nitrogen-rich gas to dense, actively evolving environments, but do not establish a unique enrichment or ionization mechanism. 
In the following, we discuss the stellar sources of the nitrogen-rich material, the environments that may favor its enrichment, and how these environments could connect nitrogen enhancement to AGN activity.

\subsection{The Origin of the Nitrogen-rich Gas: Massive-star Enrichment?}
\label{sec:discussion-n-origin}

Elevated N/O and N/C, together with ordinary or sub-solar C/O, suggest enrichment by CNO-cycle hydrogen-burning products, in which carbon and oxygen are converted into nitrogen. 
Several stellar channels can release such processed material into the surrounding gas.
WN/WNh stars can expose and eject such material through strong winds on Myr timescales \citep{Berg2026ApJ..1003..112B}. 
VMSs ($M_\star\sim10^2$--$10^3\,M_\odot$) provide a similarly prompt enrichment channel through their strong, N-rich winds \citep{Vink2023A&A...679L...9V,Shi2026ApJ...997..309S}, 
while SMS ($M_\star\sim10^3$--$10^5\,M_\odot$) pollution in dense proto-cluster environments has been proposed to reproduce the extreme nitrogen enrichment of high-redshift N-emitters \citep{Charbonnel2023A&A...673L...7C,Ebihara2026A&A...710A.239E}. 
Rapidly rotating Population~III stars can also produce large amounts of primary nitrogen through rotational mixing \citep{Nandal2024A&A...688A.142N}, although this very low-metallicity channel may be less directly applicable to the DIVER sample.

Several DIVER measurements are consistent with a contribution from young massive stars.
The galaxy N-emitters have $\mathrm{SFR}_{10}/\mathrm{SFR}_{100}\simeq7$--10, indicating strong recent bursts (Section~\ref{sec:sfh}),
while the UV doublets resolved in four objects trace dense ionized gas (Section~\ref{sec:n_e}).
In DIVER-1010260, the similar redshifted centroids of the broad \lya\ and \civ\ components, both near $+700~\mathrm{km\,s^{-1}}$, 
could indicate related gas motions associated with stellar feedback, 
although resonant scattering complicates this interpretation. 
Taken together, the recent bursts, high nebular densities, and possible feedback signatures are consistent with young massive stars in dense environments, 
where stellar winds could supply CNO-processed material to the surrounding gas.
The possible role of AGNs will be discussed in Section~\ref{sec:discussion-agn}.

We nevertheless lack direct evidence identifying the polluting stars. 
No secure \nv\ P-Cygni profile, broad stellar \heii, or optical WR bump is established in the available spectra; 
the $\sim2\sigma$ excess near \nv\ in DIVER-1020514 is not a detection. 
Such features have provided more direct evidence for WN or VMS populations in other high-redshift systems \citep{Berg2026ApJ..1003..112B,MarquesChaves2026A&A...711L...3M,Yang2026arXiv260818212Y,Chen2026arXiv260812699C}.
DIVER N-emitters have fainter observed UV continua than these comparison systems, and deeper spectroscopy is needed to search for similar stellar signatures.
Our results therefore suggest massive-star enrichment as a plausible explanation, while leaving the specific stellar population responsible uncertain.

\subsection{A Connection to Proto-globular-cluster Formation?} 
\label{sec:discussion-gc}

The combination of CNO-processed enrichment and dense star-forming environments motivates a comparison with globular-cluster formation.
Abundance studies of Galactic GCs provide a fossil record of early enrichment: the CN--CH anticorrelation among unevolved stars and the widespread Na--O anticorrelation show that their light-element variations cannot arise solely from red-giant mixing \citep{Briley1994AJ....108.2183B,Carretta2009A&A...505..117C}.
These patterns indicate high-temperature hydrogen processing, although the polluters remain debated \citep{Gratton2019A&ARv..27....8G}. The overlap between DIVER N-emitters and N-rich GC stars in C--N--O abundance space (Section~\ref{sec:gc-comparison}) therefore motivates a possible connection to GC formation, as proposed for other high-redshift N-emitters \citep{Charbonnel2023A&A...673L...7C,DAntona2023A&A...680L..19D,Senchyna2024ApJ...966...92S,DAntona2025A&A...700A.265D,Ji2026MNRAS.545f2110J,DAntona2026arXiv261211943D}.

The physical conditions provide complementary support.
The measured electron densities correspond to local ionized-gas thermal pressures of $P_{\rm th}/k\simeq2n_{\rm e}T_{\rm e}\sim10^9$--$10^{10}~\mathrm{K\,cm^{-3}}$ at $T_{\rm e}\sim10^4$ K.
Such pressures, together with intense star formation, are compatible with conditions that may favor bound-cluster formation \citep{Kruijssen2012MNRAS.426.3008K,Adamo2015MNRAS.452..246A}.
Independently, using $\Sigma_{\rm SFR}={\rm SFR}/2\pi r_{\rm e}^{2}$, we derive $\Sigma_{\rm SFR,10}>35.7$ and $\simeq6.9~M_{\odot}~{\rm yr^{-1}~kpc^{-2}}$ for DIVER-1010260 and DIVER-1035191, respectively, 
with DIVER-1010260 reaching $\Sigma_{\rm SFR,3}>89.3~M_{\odot}~{\rm yr^{-1}~kpc^{-2}}$.
Integrated over 10 Myr, the recent SFR of DIVER-1010260 implies a formed stellar mass surface density of $>357~M_{\odot}~{\rm pc^{-2}}$, consistent with the characteristic lower envelope of $\sim10^{2.5}~M_{\odot}~{\rm pc^{-2}}$ for the N/O-enhanced population \citep{Ji2026MNRAS.545f2110J}.
Our estimates represent galaxy-scale averages rather than individual clusters. 
The combined two-clump size of DIVER-1035191 may also dilute more concentrated activity within either component.

The abundance patterns and high $\Sigma_{\rm SFR}$ are thus compatible with young massive cluster formation. 
However, the measured galaxy sizes exceed the parsec to tens-of-parsec scales of individual star clusters identified in strongly lensed high-redshift galaxies \citep{Vanzella2023ApJ...945...53V,Adamo2024Natur.632..513A}. 
The DIVER N-emitters may host unresolved cluster-forming regions, but confirming a GC progenitor connection requires spatially resolved stellar and nebular observations.
The chemical comparison also remains qualitative, as it compares nebular ionic abundance proxies with stellar photospheric abundances.

\subsection{Nitrogen Enhancement and AGN Activity}\label{sec:discussion-agn}

Nitrogen-rich quasars have been known for decades \citep{Shields1976ApJ...204..330S,Bentz2004AJ....128..561B}. 
JWST has revealed nitrogen-rich systems with possible AGN signatures, including GS~3073, GN-z11, GHZ9, and CANUCS-LRD-z8.6 \citep{Ji2024MNRAS.535..881J,Maiolino2024Natur.627...59M,Napolitano2025ApJ...989...75N,Tripodi2025NatCo..16.9830T,Morishita2026ApJ...998..175M,Koller2026arXiv261210943K}. 
Stacked broad-line AGN spectra also show elevated nitrogen abundances and dense gas \citep{Isobe2025MNRAS.541L..71I}, 
while deep LRD spectroscopy reveals nitrogen-rich gas in compact nuclear environments \citep{Tang2026arXiv260911094T}. 
However, the strength of this association remains uncertain: \citet{Rusakov2026arXiv260618334R} find an AGN incidence among N/O-enhanced galaxies comparable to that of their parent population.

Our incidence measurements suggest a possible association within DIVER (Section~\ref{sec:n-fraction}). 
At $z\in[5,7)$, where H$\alpha$ coverage allows more reliable host classification, N-emitters constitute three of six broad-H$\alpha$ AGNs, compared with none of 58 securely classified SFGs.
Including marginal candidates preserves this difference, although the small sample and differing line-detection sensitivities limit the population-level interpretation (Tables~\ref{tab:n-candidates} and \ref{tab:n-fraction}). 
These incidences depend on both nitrogen enrichment and line visibility and cannot yet constrain the enrichment timescale.
The broad \lya\ component in DIVER-1020514 and the broad, blueshifted \civ\ component in DIVER-1087388 also reveal complex gas kinematics (Figure~\ref{fig:civ-broad}).
These components could arise in gas near the accreting black hole or in AGN-associated outflows.
However, outflows driven by stellar feedback cannot be excluded.

One possible explanation is that gas-rich galactic nuclei provide dense environments favorable for massive-star enrichment.
Observations of nuclear stellar populations and AGN hosts indicate that concentrated star formation and black-hole growth can occur in the same central environments \citep{Davies2007ApJ...671.1388D,Neumayer2020A&ARv..28....4N}.
Massive stars formed in these regions could enrich the surrounding gas in nitrogen, while accretion onto a central black hole produces AGN signatures \citep{Partmann2025MNRAS.537..956P,Mayer2025ApJ...981L..28M}. 
Simulations further show that runaway stellar collisions in sufficiently dense, metal-poor clusters can form massive stars that subsequently collapse into black-hole seeds \citep{Rantala2025MNRAS.542L..78R,Vergara2026A&A...707A..71V}.
Evidence for VMS populations in GN-z11 has motivated a possible connection to black-hole seeding in dense clusters \citep{Chen2026arXiv260812699C}, while COLA1 exhibits both VMS-like stellar features in the rest-UV and LRD-like signatures in the rest-optical \citep{Torralba2026arXiv261029887T}.

In addition, a harder AGN ionizing spectrum may enhance the visibility of high-ionization lines such as \niv\ and \civ\ by changing their ionic fractions and emissivities, increasing detection rates even at similar elemental abundances.
The brighter nitrogen lines in the BLAGN DIVER-1020514 and the LRD DIVER-1087388 may also make them easier to identify as N-emitters.
The higher N-emitter incidence among AGNs may therefore reflect favorable enrichment environments, enhanced line visibility, or both.

\section{Conclusions} \label{sec:conclusion}

Using deep, medium-resolution rest-frame UV JWST/NIRSpec spectroscopy from DIVER, we identify five N-emitters at $5<z<9$, comprising two star-forming galaxies (DIVER-1010260 and DIVER-1035191), two BLAGNs (DIVER-1020514 and DIVER-1217707), and one LRD (DIVER-1087388). Our main conclusions are:

\begin{itemize}

\item The N-emitters exhibit N/O enhancement of approximately 0.7--1.5 dex relative to local \ion{H}{2} regions at comparable sub-solar O/H.
Four sources have $\log(n_{\rm e}/{\rm cm^{-3}})=4.9$--5.6, corresponding to local thermal pressures of $P_{\rm th}/k\sim10^9$--$10^{10}~{\rm K\,cm^{-3}}$.
The four sources with carbon constraints also show elevated N/C without enhanced C/O, consistent with CNO-processed enrichment, although absolute abundance ratios remain subject to ionization corrections.

\item UV line diagnostics indicate hard ionizing fields of potentially different origins.
Within the adopted grids, AGN photoionization is required for the BLAGN DIVER-1020514, while stellar models remain consistent with the narrow-line ratios of the LRD DIVER-1087388 and the BLAGN DIVER-1217707.
DIVER-1010260 lies beyond the adopted stellar grids.
Broad \lya\ and \civ\ components may trace stellar- or AGN-driven outflows, although resonant scattering complicates their kinematic interpretation.

\item The N-emitters are compact but are not an exceptionally luminous or ultracompact population. They span $-20.6\lesssim M_{1500}\lesssim-19.3$.
DIVER-1010260 is unresolved with $r_e<0.14$ kpc, while the four resolved sources have $r_e=0.16$--$0.56$ kpc.
The largest system, DIVER-1035191, comprises two clumps whose individual contributions to the nitrogen emission remain unknown.
The galaxy N-emitters have $M_\star\sim10^8\,M_\odot$ and $\mathrm{SFR}_{10}/\mathrm{SFR}_{100}\simeq7$--10, indicating strong recent bursts.

\item GC-like abundance patterns, high gas pressures, and intense recent star formation are consistent with massive-star enrichment in cluster-forming environments.
The galaxy-scale sizes permit unresolved cluster-forming regions but do not identify individual proto-GCs.
No secure WR/VMS signatures or robust DLA absorption are established, leaving the stellar polluters and neutral-gas columns poorly constrained.

\item Within the DIVER grating sample at the adopted depth thresholds, the N-emitter incidence tentatively rises from approximately 4\% at $z\in[5,6)$ to 20\% at $z\in[8,10)$.
At $z\in[5,7)$, it is higher among broad-\ha\ AGNs (3/6; 50\%) than securely classified SFGs (0/58; $<2\%$).
Including marginal candidates increases the incidence estimates without changing these qualitative trends.
The AGN association may reflect dense environments that facilitate both black hole formation and nitrogen enrichment, enhanced nitrogen-line visibility under AGN ionization, or both, although the small sample warrants caution.

\end{itemize}

Strong UV nitrogen emission thus traces enriched gas across diverse hosts, with stellar enrichment and the ionizing source playing distinct roles.
Deeper, spatially resolved spectroscopy is needed to identify the polluters and locate the nitrogen-rich gas.

\begin{acknowledgments}
We would like to thank Daniel Schaerer for helpful discussions.
ZC acknowledges support from National Key R\&D
Program of China (grant No. 2023YFA1605600), National Natural Science Foundation of China (\#12525303), Tsinghua University Initiative Scientific Research Program, and New Cornerstone Science Foundation through the XPLORER PRIZE. 
AJB acknowledges funding from the “FirstGalaxies” Advanced Grant from the European Research Council (ERC) under the European Union’s Horizon 2020 research and innovation program (Grant agreement No. 789056).
BER acknowledges support as a Distinguished Visitor at the Institute of Astronomy at the University of Cambridge.
This work is based on observations made with the NASA/ESA/CSA James Webb Space Telescope. The data were obtained from the Mikulski Archive for Space Telescopes at the Space Telescope Science Institute, which is operated by the Association of Universities for Research in Astronomy, Inc., under NASA contract NAS5-03127 for JWST. 
These observations are associated with program \#8018 (DIVER), \#7935 (EMERALD), \#1895 (FRESCO), \#3577 (CONGRESS), and \#1181 (JADES).
JWST data used in this paper can be found in MAST: \href{https://doi.org/10.17909/yzc5-je19}{10.17909/yzc5-je19}.
Further information and data products are available from JADES (\url{https://jades-survey.github.io/}), FRESCO (\url{https://jwst-fresco.astro.unige.ch/}), and CONGRESS (\href{https://doi.org/10.17909/6RFK-6S81}{10.17909/6RFK-6S81}).
The authors acknowledge the use of ChatGPT to assist with language editing, code development, and figure generation. All AI-assisted outputs were carefully reviewed and validated by the authors.
\end{acknowledgments}





%
\facilities{JWST (NIRCam, NIRSpec)}



\appendix

\section{Luminosity and Size Measurements} \label{app:M1500+re}

We derive $M_{1500}$ from the point-spread function (PSF)-matched \texttt{KRON\_CONV} photometry in the JADES DR5 catalog. 
For each source, at least two positive, finite measurements are required in bands with pivot wavelengths corresponding to $1216<\lambda_{\rm rest}<3646$~\AA. These fluxes are fitted with
$\log f_\nu=\log f_{\nu,1500}+\alpha_\nu\log(\lambda_{\rm rest}/1500\,{\rm \AA})$,
using the photometric uncertainties as weights, where $\beta_{\rm UV}=\alpha_\nu-2$ for $f_\lambda\propto\lambda^{\beta_{\rm UV}}$. The fitted normalization is converted to
$M_{1500}=m_{1500}-{\rm DM}(z)+2.5\log(1+z)$.

Rest-frame UV sizes are measured from the JADES NIRCam mosaics in the wide band closest to $1500(1+z)$~\AA. 
For each source, the local background and noise are estimated from source-free pixels and neighboring objects in the JADES segmentation map are masked. 
A PSF-convolved elliptical Sérsic model is fitted with the centroid, total flux, major-axis effective radius, Sérsic index, axis ratio, position angle, and constant background allowed to vary. 
Filter-dependent PSFs are generated with the \texttt{stpsf} package \citep{Perrin2014SPIE.9143E..3XP}. 
We report the intrinsic circularized radius, $r_e=r_{e,\mathrm{maj}}\sqrt{q}$. 
A source is considered resolved when the Sérsic model improves upon the PSF-only fit with an F-statistic of $F>5$ and $r_e$ exceeds the PSF half-width at half-maximum (HWHM). 
For unresolved sources, the PSF HWHM is reported as a resolution limit.

\begin{figure}[htbp]
\centering
\includegraphics[width=\linewidth]{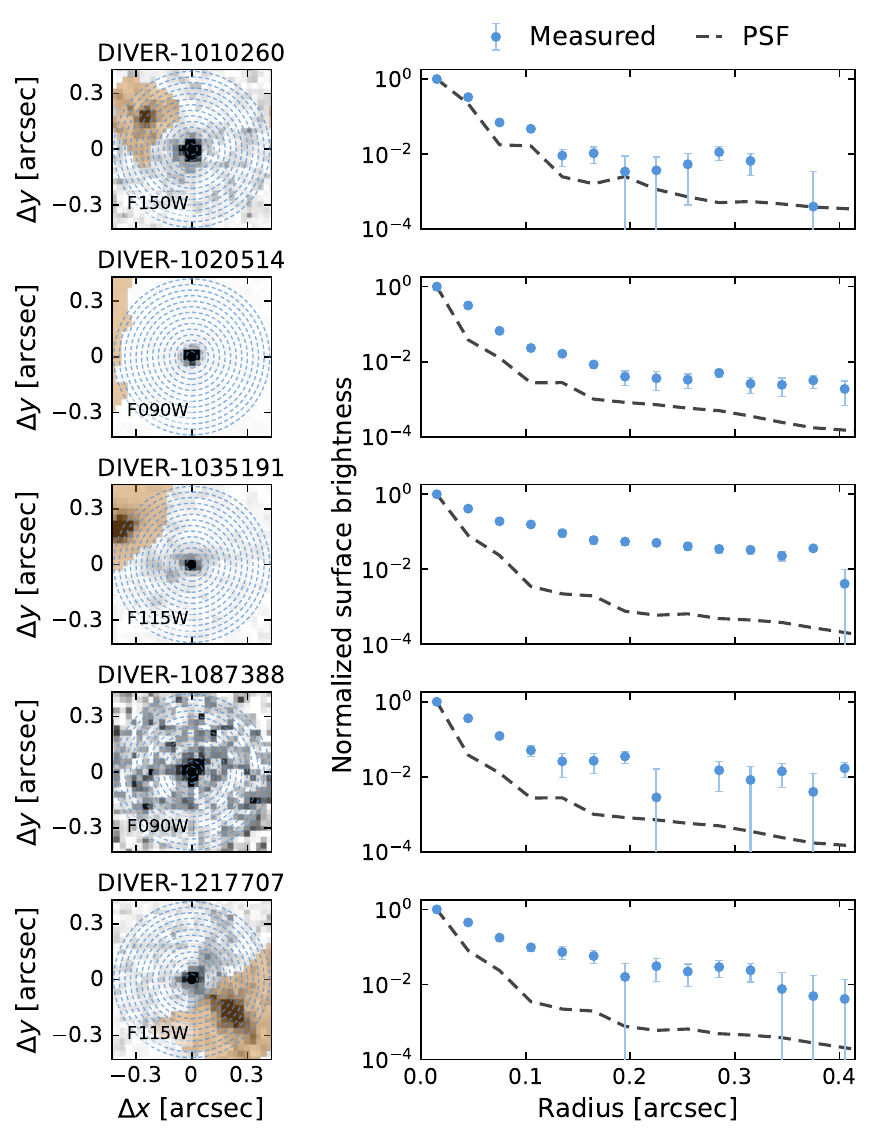}
\caption{Rest-frame UV radial profiles for the DIVER N-emitters. \textbf{Left:} NIRCam cutouts used for size measurements, with neighbor masks and overlaid circular annuli. \textbf{Right:} Normalized radial surface-brightness profiles compared with filter-matched \texttt{stpsf} models.}
\label{fig:re-profiles}
\end{figure}

As an additional check on the rest-frame UV size measurements, we construct radial surface-brightness profiles of the five N-emitters in the NIRCam wide band closest to rest-frame 1500~\AA. 
After masking neighboring objects with the JADES segmentation map, 
the profiles are measured in circular annuli centered on the fitted centroid, 
normalized to the central surface brightness, and compared with the filter-matched \texttt{stpsf} profiles.
Figure~\ref{fig:re-profiles} shows the image cutouts and normalized profiles. 
DIVER-1010260 has a profile broadly consistent with the PSF, supporting its classification as unresolved in the rest-UV. 
The other four N-emitters show profiles that are broader than the PSF over radii of $\sim0.05$--$0.4''$, consistent with the resolved classifications from the PSF-convolved Sérsic fits.

\begin{figure}[htbp]
\centering
\includegraphics[width=\linewidth]{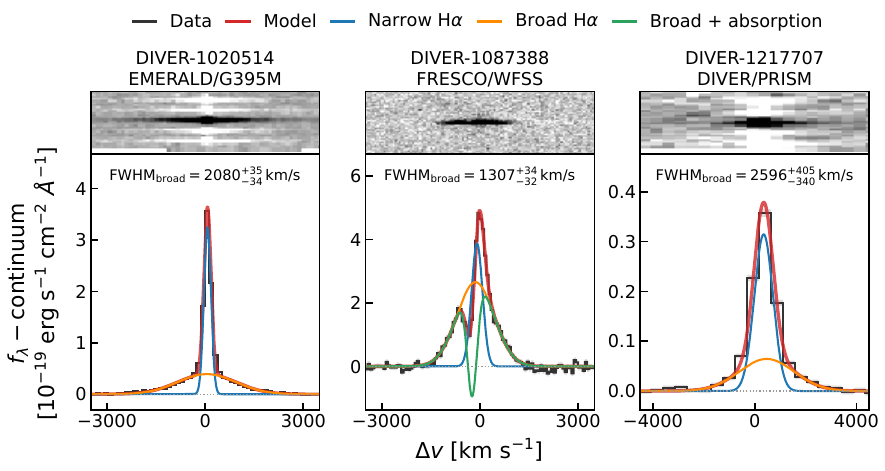}
\caption{Broad-\ha\ fits with \texttt{unite} for the three broad-\ha\ N-emitters. Upper panels show the 2D spectra; lower panels show the continuum-subtracted 1D spectra (black) and uncertainties (gray). Red, blue, and orange curves show the total, narrow, and broad models, respectively; green includes broad emission and absorption.}
\label{fig:broad-Ha-fits}
\end{figure}

\begin{figure}[htbp]
\centering
\includegraphics[width=\linewidth]{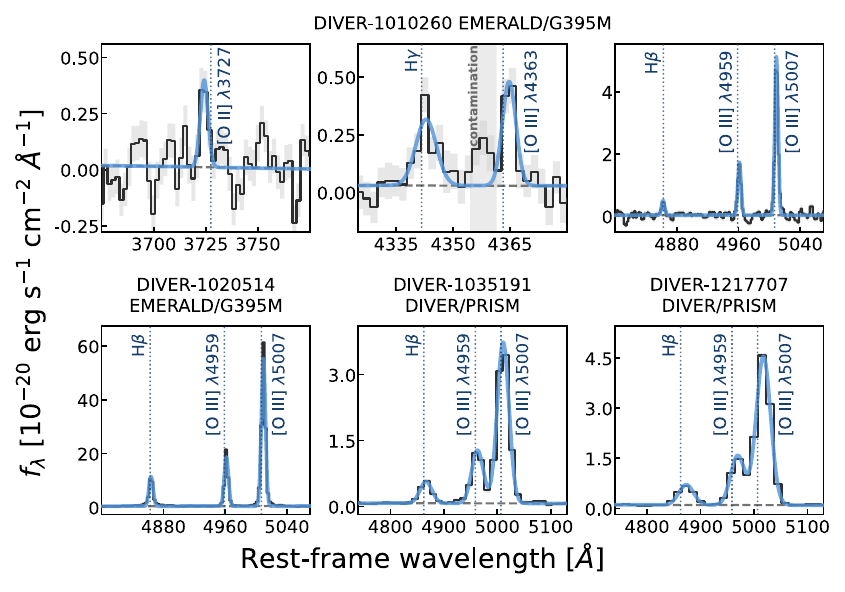}
\caption{Rest-optical emission-line fits used to derive gas-phase oxygen abundances. Spectra and uncertainties are shown in black and gray; blue solid and gray dashed curves show the total models and local linear continua, respectively. }
\label{fig:oxygen-abundance-fits}
\end{figure}

\section{Rest-optical Spectral Fitting and Oxygen Abundances}\label{sec:opt-spec}

Three N-emitters show broad \ha\ emission: DIVER-1020514 in EMERALD/G395M, DIVER-1087388 in FRESCO/WFSS, and DIVER-1217707 in DIVER/PRISM spectroscopy (Figure~\ref{fig:broad-Ha-fits}).
For DIVER-1217707, \ha\ lies near $5\,\mu$m, at the higher-resolution end of PRISM, and adding a broad component is strongly favored, with $\mathrm{BIC}_{\rm narrow}-\mathrm{BIC}_{\rm narrow+broad}\simeq73$.
We fit these spectra using \texttt{unite} \footnote{\url{https://github.com/TheSkyentist/unite}} \citep{hviding_unite}, adopting its built-in NIRSpec point-source LSFs \citep{deGraaff2024AandA...684A..87D} and a wavelength-dependent Gaussian LSF for WFSS.
The inferred intrinsic broad-component FWHMs are $2080^{+35}_{-34}$, $1307^{+34}_{-32}$, and $2596^{+405}_{-340}~\mathrm{km\,s^{-1}}$, respectively.

Figure~\ref{fig:oxygen-abundance-fits} presents the rest-optical emission-line fits used to estimate oxygen abundances, 
based on EMERALD G395M spectra for DIVER-1010260 and DIVER-1020514 and the DIVER PRISM spectra for DIVER-1035191 and DIVER-1217707. 
Within each spectral window, the local continuum is modeled as a linear function and emission lines are fitted with Gaussian profiles, imposing the theoretical flux ratio $f_{\lambda5007}/f_{\lambda4959} = 2.98$.

We adopt the high-redshift strong-line calibrations of \citet{Sanders2026ApJ..1003..228S}, parameterized as $\log R=\sum_i c_i x^i$, where $x=12+\log(\mathrm{O/H})-8.0$. 
For O3 = \oiii$\,\lambda5007$/\hb, the calibration is $\log\mathrm{O3}=0.852-0.162x-1.149x^2-0.553x^3$, 
while O2 = \oii$\,\lambda\lambda3727,3729$/\hb\ follows $\log\mathrm{O2}=0.172+0.954x-0.832x^2$. 
Both relations are valid over $7.3\leq12+\log(\mathrm{O/H})\leq8.6$, with intrinsic oxygen-abundance scatters of 0.14 and 0.22~dex for O3 and O2, respectively. 
We employ O3 for DIVER-1020514, DIVER-1035191 and DIVER-1217707, and O2 for DIVER-1010260, as the measured $\log\text{O3} = 1.053 \pm 0.070$ of the latter exceeds the calibration maximum ($\log\text{O3} \approx 0.86$). 
For DIVER-1010260, its measured ratio of $\text{\hg}/\text{\hb} = 0.83 \pm 0.18$ does not imply positive attenuation, so no dust correction is applied. 
To resolve the double-valued nature of these calibrations, we use stellar mass as a branch prior. 
We adopt the low-metallicity branch given the relatively low stellar masses of these sources.
The \texttt{Prospector} fits yield $\log(M_\star/M_\odot)\approx8$ for the two galaxies, DIVER-1010260 and DIVER-1035191 (Section~\ref{sec:sfh}), while image decomposition gives $\log(M_\star/M_\odot)=8.32\pm0.08$ for DIVER-1020514 \citep{Ma2026arXiv260115962M}.
For DIVER-1217707, SED fitting with the same method as in Section~\ref{sec:sfh}, assuming an entirely stellar continuum, yields only $\log(M_\star/M_\odot)=8.23^{+0.28}_{-0.07}$ (Table~\ref{tab:host-properties}); an AGN contribution would likely lower the inferred stellar mass.
The oxygen-abundance uncertainties propagated from the line measurements are combined in quadrature with the intrinsic calibration scatter to yield the total uncertainties reported in Section~\ref{sec:O/H} and Table~\ref{tab:chemical-abundances}.

\section{Selection of the Globular-Cluster Comparison Sample}
\label{app:gc-sample}

We construct the GC comparison sample from the SDSS APOGEE DR17 value-added catalog of \citet{Schiavon2024MNRAS.528.1393S}.
We select likely members (\texttt{iFlag}=0) and retain the highest-S/N entry for each star with multiple catalog entries.
We require reliable Fe, C, N, and O abundance measurements, each with a reported uncertainty below 0.2 dex, together with ${\rm S/N}>100$ and $1.5<\log g<3$, where $g$ is in ${\rm cm\,s^{-2}}$.
Only clusters containing at least five stars after these cuts are retained, yielding 1730 stars across 24 GCs.
The surface-gravity cut restricts the comparison to a narrower range of evolutionary stages and excludes the most evolved, lowest-gravity giants.
To prevent clusters with more observed members from dominating the comparison, each selected star is assigned a weight proportional to $1/N_k$, where $N_k$ is the number of selected stars in its parent cluster.
We construct a weighted two-dimensional kernel density estimate in each abundance plane.
The dashed contours in Figure~\ref{fig:n-abundance} enclose 5, 16, 50, 84, and 95 per cent of the integrated probability, defining the empirical GC distributions used in Section~\ref{sec:gc-comparison}.


\bibliography{main}{}
\bibliographystyle{aasjournalv7}



\end{document}